\documentclass[twocolumn]{aastex701}
\usepackage{amsmath}

\newcommand{\Rg}{R_{\rm g}}
\newcommand{\Msun}{M_{\odot}}

\begin{document}

\title{Warped Accretion Disks around Black Holes. I. Continuum Reverberation Mapping}

\correspondingauthor{Bei You}
\email{youbei@whu.edu.cn}

\author{Bo-An Chen}
\affiliation{School of Physics, Wuhan University, Wuhan 430072, China}
\email{chenboan@whu.edu.cn}

\author{Bei You}
\affiliation{School of Physics, Wuhan University, Wuhan 430072, China}
\email{youbei@whu.edu.cn}

\author{Hai-Cheng Feng}
\affiliation{Yunnan Observatories, Chinese Academy of Sciences, Kunming 650216, Yunnan, China}
\affiliation{Key Laboratory for the Structure and Evolution of Celestial Objects, Chinese Academy of Sciences, Kunming 650216, Yunnan, China}
\affiliation{Center for Astronomical Mega-Science, Chinese Academy of Sciences, 20A Datun Road, Chaoyang District, Beijing 100012, China}
\email{hcfeng@ynao.ac.cn}

\author{Sha-Sha Li}
\affiliation{Yunnan Observatories, Chinese Academy of Sciences, Kunming 650216, Yunnan, China}
\affiliation{Key Laboratory for the Structure and Evolution of Celestial Objects, Chinese Academy of Sciences, Kunming 650216, Yunnan, China}
\affiliation{Center for Astronomical Mega-Science, Chinese Academy of Sciences, 20A Datun Road, Chaoyang District, Beijing 100012, China}
\email{lishasha@ynao.ac.cn}

\begin{abstract}
Continuum reverberation mapping measures light-travel delays between wavebands to probe the accretion disk.
Intensive campaigns generally find inter-band lags that follow $\tau\propto\lambda^{4/3}$ but are $\sim$2--3 times longer than predicted by the simplest X-ray reprocessing of a standard thin disk.
We compute the lamppost response of a steady Bardeen--Petterson warped disk whose background temperature includes disk--disk self-irradiation.
The warp makes a sector outside the warp radius hotter and more effectively irradiated, shifting the optical response outward and lengthening the lag by a factor of $\sim 2$--$3$.
Applied to the AGN~STORM monitoring campaign of NGC~5548, a warped, self-irradiated disk brings the optical $\tau_{\rm obs}/\tau_{\rm theory}$ near unity, whereas a flat disk at the same parameters remains at $\tau_{\rm obs}/\tau_{\rm theory}\sim2.6$.
Similar inter-band lags are also recovered for other intensive continuum campaigns, for most sources without fine-tuning.
The same geometry can capture the overall frequency dependence of the NGC~5548 lags, but a residual may remain at low frequencies ($\lesssim 0.025~{\rm day}^{-1}$), possibly due to the broad-line region.
Continuum reverberation mapping may therefore constrain the warp radius of Bardeen--Petterson disks, especially with mid- and high-frequency lags.

\end{abstract}


\section{Introduction}
\label{sec:intro}
Gas fed from galactic scales need not share the supermassive black hole's spin axis, so Lense--Thirring (LT) torques are expected to produce a Bardeen--Petterson (BP) warp: an inner disk aligned with the black hole and an outer disk misaligned \citep{Bardeen1975,Papaloizou1983,Scheuer1996,Pringle1992,Ogilvie1999}. 
The two meet near a characteristic warp radius \(r_{\rm warp}\sim10^{2}\,\Rg\) (\(\Rg=GM/c^{2}\) is the gravitational radius), which is derived by comparing local LT precession time and the warp-diffusion time.
The inner disk aligns on \(t_{\rm in}\sim r_{\rm warp}^{2}/\nu_{2}\sim10^{2}\,(M/10^{8}\,\Msun)\,\rm yr\), with $\nu_{2}$ the vertical shear viscosity, whereas the black hole and the outer disk align on \(t_{\rm out}\sim J_{\rm bh}/T_{\rm LT}\sim10^{5}\)--\(10^{6}\,\rm yr\), where $J_{\rm bh}$ is the angular momentum of the black hole and $T_{\rm LT}$ is the Lense--Thirring torque integrated over the warped disk \citep{Natarajan1998,King2005,King2006,Lodato2006,Li2013,Li2015}.
So, during a single episode of AGN activity, a BP warp can form rapidly and remain for a long time.

Similar geometry is also considered in tidal disruption events (TDEs).
The stellar debris is generally misaligned with the black-hole spin, so Lense--Thirring torques are expected to warp the newly formed disk \citep{Xiang-Gruess2016,Ivanov2018,Zanazzi2019,Mummery2026b}.
Warped TDE disks have further been considered in quasi-periodic eruptions (QPEs): collisions between an extreme-mass-ratio inspiral and a warped disk can produce correlated long/short and strong/weak recurrence patterns \citep{Chen2026}, and a similar consideration is supported by \citet{Chakraborty2026}.

Although Bardeen–Petterson warps are widely expected in misaligned accretion flows, observational constraints on the geometry remain limited.
Previous studies have shown that warped disks modify the irradiation of the disk.
Reprocessing on BP-warped disks can produce asymmetric or multi-peaked Balmer profiles \citep{Bachev1999,Wu2010}.
Fe~K reverberation has been proposed to constrain the warp geometry in TDEs \citep{Zhang2019}.
Recently, self-irradiation of warped disks has been studied in black hole binaries \citep{Speicher2025} and in late-time TDEs \citep{Mummery2026}.
Both studies found that the temperature distribution differs from that of a flat disk.

The temperature distribution of the accretion disk can be probed through the optical/UV continuum of an active galactic nucleus (AGN), which is widely attributed to a geometrically thin, optically thick disk \citep[e.g.,][]{Rees1984}.
In the standard thin-disk model \citep{Shakura1973}, the effective temperature falls as $T\propto R^{-3/4}$ with radius $R$, so the characteristic emitting radius scales as $R\propto\lambda^{4/3}$ with wavelength $\lambda$.
Continuum reverberation mapping (RM) tests that relation by measuring inter-band light-travel delays \citep{Krolik1991,Collier1999,Sergeev2005,Cackett2007}: when a central lamppost source illuminates the disk, shorter wavelengths respond before longer ones.
Intensive multiwavelength campaigns recover the expected $\tau\propto\lambda^{4/3}$ trend, yet with a normalization $\tau_{\rm obs}/\tau_{\rm theory}$ typically $\sim2$--$3$ times larger than a standard disk at the adopted $M$ and $\dot{m}$ \citep[e.g.,][]{Shappee2014,Edelson2015,Fausnaugh2016,Edelson2019,Cackett2021,Zhou2025,Feng2026}---the continuum ``size problem''.

Several further facts strain a pure standard disk lamppost model.
Lags near the Balmer jump are systematically longer than the $\lambda^{4/3}$ trend \citep{Edelson2015,Cackett2018,Edelson2019,Feng2026}.
Frequency-resolved continuum lags in NGC~5548, Mrk~335, and Mrk~817 recover near-disk delays at high temporal frequency but much longer delays at low frequency, implying an extended reprocessor in addition to the disk \citep{Cackett2022,Lewin2023,Lewin2024}.
X-ray and UV variations are frequently weakly correlated \citep{Edelson2019,Starkey2017,Gardner2017,Montano2026}.
In the X-ray weak AGN Mrk 304, the corona is also energetically insufficient to power the observed optical/UV variability by reprocessing alone \citep{Marculewicz2023,Marculewicz2026}.
These tensions indicate that the simplest X-ray reprocessing picture may be incomplete. 
The disk may differ from a standard thin disk or a third component, such as diffuse continuum from the broad-line region (BLR), may contribute.

Diffuse continuum from BLR gas---free--free, free--bound, and scattered emission from the same photoionized material that produces the broad lines---can supply a substantial fraction of the optical continuum and of the observed lag spectrum \citep{Korista2001,Lawther2018,McHardy2018,KoristaGoad2019,Chelouche2019,Netzer2022,Guo2022b,Netzer2025,Fu2026}.
Properties of the BLR and of a standard disk can be jointly inferred from broad-band light curves \citep[e.g.,][]{Jung2026}.
Obscuring gas along the line of sight can also lengthen the lags. A uniform Swift sample finds that the lag excess correlates strongly with X-ray column density, and that unobscured sources are consistent with standard-disk predictions \citep{Lewin2025}.

Several models beyond simplest X-ray reprocessing of a standard thin disk have also been proposed.
Novikov--Thorne accretion disk with a sufficiently elevated source can reproduce the observed UV/optical lags \citep{Kammoun2019,Kammoun2021,Kammoun2023}.
The lags can also be lengthened by electron scattering in a non-blackbody atmosphere \citep{Hall2018,Salvesen2022,Wang2025}, by a steep rim or ripples on the disk surface \citep{Starkey2023}, or by reprocessing in a disk wind \citep{Sun2019,Chan2025}.
Recent radiation-MHD simulations show that a thicker disk, together with intrinsic fluctuations, can produce continuum lags longer than the light-travel time and weak X-ray/UV correlations \citep{Secunda2026}.
Corona-heated accretion-disk reprocessing (CHAR) instead drives disk variability by magnetic coupling to the corona, without radiative lamppost irradiation \citep{Sun2020CHAR,Chen2024CHAR}.

Here we present a warped-disk model for AGN continuum reverberation.
The paper is organized as follows.
In Section~\ref{sec:method} we solve for the geometry of a steady warped disk and its temperature profile with self-irradiation; we then compute its response to a lamppost drive, and the corresponding centroid and frequency-dependent lags.
In Section~\ref{sec:5548} we apply the model to the AGN STORM monitoring campaign of NGC~5548, fitting both the interpolated cross-correlation function (ICCF) lags and frequency-dependent lags.
In Section~\ref{discussion} we discuss the implications of the model, both in NGC~5548 and in other continuum campaigns.
In Section~\ref{sec:conclusions} we summarize our conclusions.

\section{Model}
\label{sec:method}

\subsection{Warped Disk}
\label{sec:warp}

The complex tilt $W=\hat{\boldsymbol{l}}\cdot(\hat{\boldsymbol{x}}+\mathrm{i}\hat{\boldsymbol{y}})$ of an inclined disk obeys the torque equation \citep{Pringle1992,Ogilvie1999}
\begin{equation}
\label{eq:warp}
\Sigma r^{2}\Omega\,\frac{\partial W}{\partial t}
=\frac{1}{r}\frac{\partial G}{\partial r}+T,
\end{equation}
with Lense--Thirring torque $T$ and viscous torque $G$.
The equation is time dependent, and a general evolution can be followed by time-dependent numerical integration (e.g., \citealt{Li2013,Li2015}). 
If the background disk parameters (such as $r_{\rm out}$, $\Sigma$, $H/R$, and $\alpha$) are fixed, or vary on timescales much longer than the warp-propagation timescale, one can adopt the lowest-order eigenmode as a simplified description of the typical geometry \citep{Zanazzi2019,Chen2026}.

We thus adopt a steady disk background with $\Sigma\propto r^{-3/5}$ and impose a free boundary condition $G(r_{\rm in})=G(r_{\rm out})=0$, and solve for that eigenmode. 
$r_{\rm in}=r_{\rm ISCO}(a)$ is the innermost stable circular orbit (ISCO).
In the steady state, the complex amplitude
\begin{equation}
\label{eq:W_def}
\tilde{W}(r)=\sin\beta(r)\,e^{i\phi(r)}
\end{equation}
is determined by $(a,\alpha,H/R,r_{\rm out},\beta_{\rm out})$,
where $\beta(r)$ is the tilt angle and $\phi(r)$ is the twist angle.
In a thin-disk regime ($H/R<\alpha$), the inner disk aligns with the black-hole spin while the outer disk keeps inclined---the Bardeen--Petterson effect \citep{Bardeen1975,Papaloizou1983}.
We define the warp radius as,
\begin{equation}
\label{eq:rwarp}
r_{\rm warp}\equiv\arg\max\,\frac{d\beta}{dr},
\end{equation}
which is typically $\sim10^{2}\,\Rg$.
It scales as \citep[e.g.,][]{Natarajan1998}
\begin{equation}
\label{eq:li2013}
r_{\rm warp}\sim (a\,\alpha)^{2/3}\,(H/R)^{-4/3}.
\end{equation}

\begin{figure*}[t]
\centering
$\vcenter{\hbox{\includegraphics[width=0.32\textwidth]{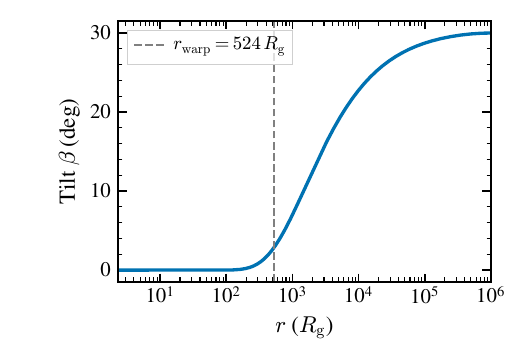}}}$\hfill
$\vcenter{\hbox{\includegraphics[width=0.32\textwidth]{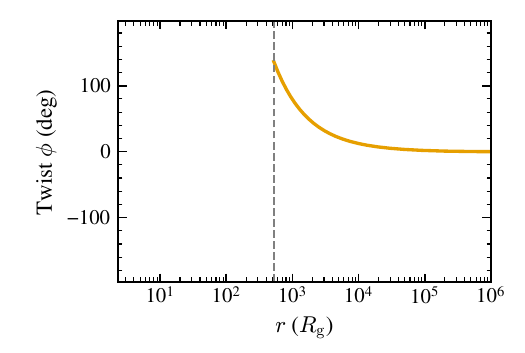}}}$\hfill
$\vcenter{\hbox{\includegraphics[width=0.32\textwidth]{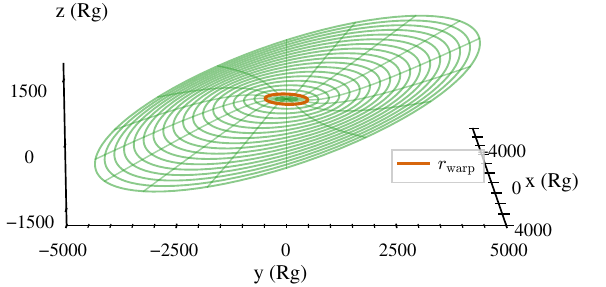}}}$
\caption{Disk structure. Left/middle: tilt $\beta(r)$ and twist $\phi(r)$ for $r\ge r_{\rm warp}$ (vertical dashed: $r_{\rm warp}$). Right: 3D surface of the warped disk.}
\label{fig:structure}

\vspace{0.6em}
\includegraphics[width=0.32\textwidth]{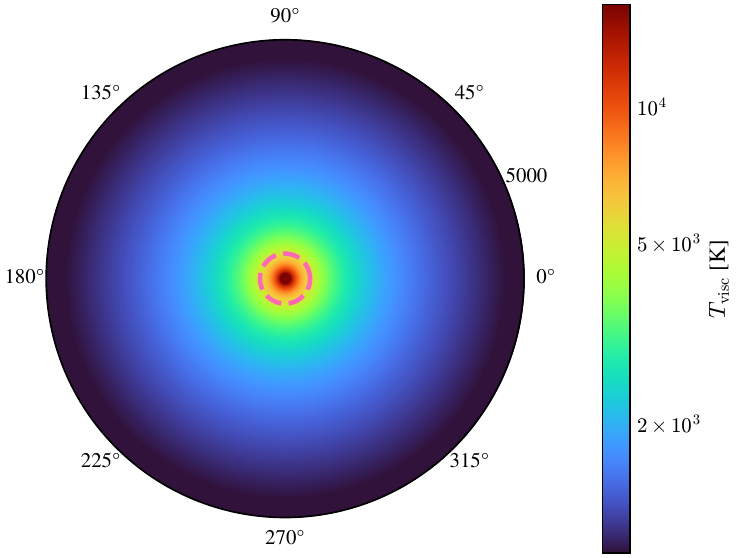}
\includegraphics[width=0.32\textwidth]{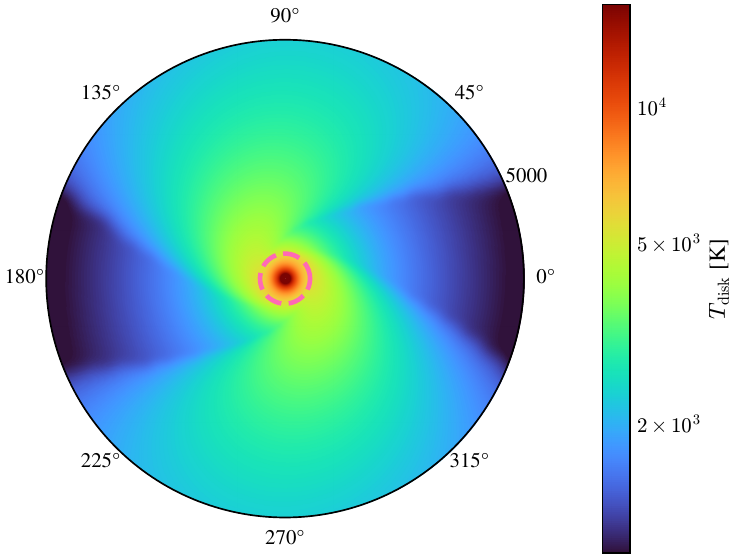}
\includegraphics[width=0.32\textwidth]{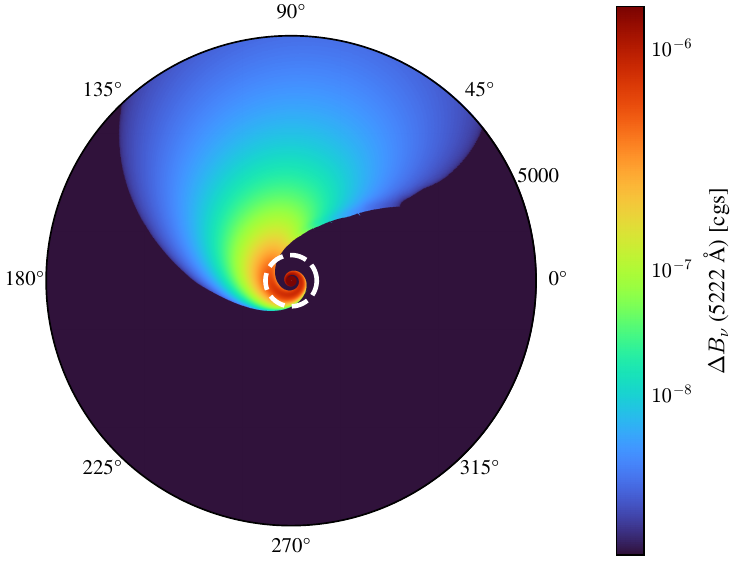}
\caption{Temperature profile and irradiation response of the warped disk.
Left: $T_{\rm visc}$. Middle: $T_{\rm disk}$ including disk--disk self-irradiation (Equation~\ref{eq:tdisk}). Right: lamppost excess $\Delta B_\nu=B_\nu(T_{\rm new})-B_\nu(T_{\rm disk})$ at $\lambda_{\rm warp}$ (Wien wavelength at $r_{\rm warp}$). The dashed circle marks $r_{\rm warp}$. The temperature maps show non-axisymmetric heating.}
\label{fig:selfmap}

\vspace{0.6em}
\includegraphics[width=\textwidth]{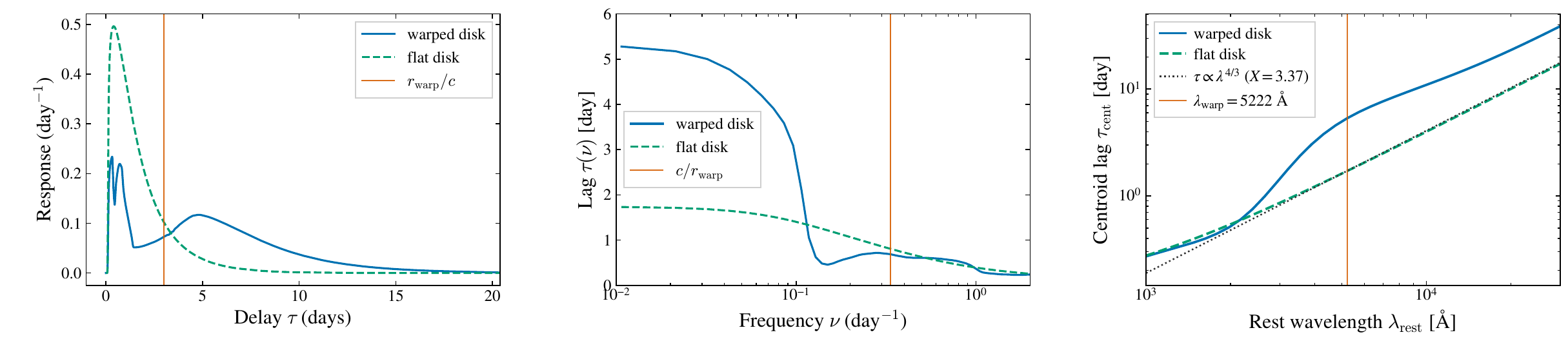}
\caption{Left: transfer function $\Psi(\tau|\lambda)$ at $\lambda_{\rm warp}$ for the warped disk (solid) versus a flat disk on the same surface grid (dashed). Vertical: $r_{\rm warp}/c$.
Middle: frequency-dependent lag $\tau(\nu)$ from the same $\Psi(\tau)$ (blue: warp; green dashed: flat). Vertical: $c/r_{\rm warp}$.
Right: centroid lag $\tau_{\rm cent}(\lambda)$ for the Table~\ref{tab:fid} parameters (blue: warp + self-irradiation; green: flat). Dotted: theoretical $\tau\propto\lambda^{4/3}$ relation. Vertical: $\lambda_{\rm warp}$. $X=3.37$ is the responsivity-weighted factor \citep[e.g.,][]{Guo2022}.}
\label{fig:tf}
\label{fig:lag}
\end{figure*}

The warped disk surface is parameterized as
\begin{equation}
\label{eq:position}
\mathbf{r}(r,\varphi)=r\begin{pmatrix}
\cos\varphi\,\cos\beta(r)\\
\sin\varphi\,\cos\beta(r)\\
\sin\beta(r)\,\sin\bigl(\varphi-\phi(r)\bigr)
\end{pmatrix}.
\end{equation}
The physical area element and unit normal are given by
\begin{align}
\label{eq:dA}
\mathrm{d}A&=\left|\frac{\partial\mathbf{r}}{\partial r}\times\frac{\partial\mathbf{r}}{\partial\varphi}\right|\,\mathrm{d}r\,\mathrm{d}\varphi,\\
\label{eq:normal}
\mathbf{n}(r,\varphi)&=\frac{\partial\mathbf{r}/\partial r\times\partial\mathbf{r}/\partial\varphi}{\bigl|\partial\mathbf{r}/\partial r\times\partial\mathbf{r}/\partial\varphi\bigr|}.
\end{align}
Figure~\ref{fig:structure} shows $\beta(r)$, the twist $\phi(r)$, and a 3D surface grid of the disk (parameters are given in Table~\ref{tab:fid}).

\subsection{Self-irradiation}
\label{sec:self}

\begin{table}[t]
\centering
\caption{Fiducial disk parameters.
$r_{\rm warp}$ is obtained by solving the warp equation for the adopted $a$, $H/R$, and $\alpha$.
}
\label{tab:fid}
\begin{tabular}{lll}
\hline
Parameter & Value & Note \\
\hline
$M$ & $10^8\Msun$ & black hole mass \\
$\dot{m}$ & $0.1$ & Eddington ratio, $L_{\rm bol}/L_{\rm Edd}$ \\
$\eta$ & $0.1$ & radiative efficiency \\
$a$ & $0.9$ & black hole spin \\
$\alpha$ & $0.1$ & viscosity \\
$H/R$ & $3\times10^{-3}$ & disk aspect ratio at $10^3\Rg$; $\propto R^{1/8}$ \\
$r_{\rm out}$ & $10^6\Rg$ & outer radius \\
$\beta_{\rm out}$ & $30^\circ$ & outer tilt \\
$i_{\rm obs}$ & $30^\circ$ & observer inclination \\
$\phi_{\rm obs}$ & $0^\circ$ & observer azimuth \\
$h_s$ & $10\Rg$ & lamppost height \\
$f_b$ & $0.01$ & $L_{\rm lamp}/(\eta\dot{M}c^{2})$ \\
\hline
$r_{\rm warp}$ & $524\Rg$ & $\max d\beta/dr$ \\
\hline
\end{tabular}
\end{table}

On a flat thin disk, the surface elements (patches) lie nearly in one plane and do not illuminate one another, so the steady temperature is set by viscous heating alone.
A warp breaks that coplanarity: faces can see each other, and disk--disk self-irradiation must be included \citep{Mummery2026,Speicher2025}.
The steady temperature then satisfies
\begin{equation}
\label{eq:tdisk}
\sigma T_{\rm disk}^{4}=F_{\rm visc}+F_{\rm self}.
\end{equation}
The viscous flux is the standard thin-disk,
\begin{equation}
\label{eq:fvisc}
F_{\rm visc}=\frac{3GM\dot{M}}{8\pi r^{3}}\Bigl(1-\sqrt{\frac{r_{\rm in}}{r}}\Bigr).
\end{equation}
Here $\dot{M}=\dot{m}\,L_{\rm Edd}/(\eta c^{2})$ is the accretion rate, $\eta$ is the radiative efficiency.
The self-irradiation term is $F_{\rm self}=Q_{\rm self}/2$, where the two-sided heating rate $Q_{\rm self}$ follows the two-cosine view factor: a patch at temperature $T$ radiates as a Lambertian $I=\sigma T^{4}/\pi$, and the contribution from a visible patch $S$ to $P$ is
\begin{equation}
\label{eq:fself}
\mathrm{d}Q_{\rm self}(P\leftarrow S)
=I_S\,\frac{|\hat{\boldsymbol{d}}\cdot\mathbf{n}_S|\,|\hat{\boldsymbol{d}}\cdot\mathbf{n}_P|}{|S-P|^{2}}\,\mathrm{d}A_S,
\end{equation}
with absolute cosines so that both faces can exchange radiation.
We iterate the self-irradiation calculation three times so that $T_{\rm disk}$ converges.
Figure~\ref{fig:selfmap} compares $T_{\rm visc}$ and $T_{\rm disk}$: viscous heating alone is nearly axisymmetric (left panel), whereas disk--disk self-irradiation raises the temperature in two opposite sectors outside $r_{\rm warp}$ (middle panel).

\subsection{Reverberation Response}
\label{sec:lags}

Adding a lamppost to the self-irradiated disk gives \citep{Krolik1991}
\begin{equation}
\label{eq:deltaB}
\sigma T_{\rm new}^{4}=\sigma T_{\rm disk}^{4}+F_{\rm lamp}.
\end{equation}
The lamppost luminosity is $L=f_b\eta\dot{M}c^{2}$, and the lamppost flux on a patch is $F_{\rm lamp}=L\mu_{\rm irr}/(4\pi D^{2})$, with $\mu_{\rm irr}=\max(\mathbf{n}\cdot\hat{\mathbf{d}},0)$ and $D=|\mathbf{r}_{\rm lamp}-\mathbf{r}|$.
The reprocessed excess is $\Delta B_\nu=B_\nu(T_{\rm new})-B_\nu(T_{\rm disk})$.
Linearizing $B_\nu$ about $T_{\rm disk}$ gives
\begin{equation}
\label{eq:weight}
\Delta B_\nu\propto B_\nu(T_{\rm disk})\,\frac{F_{\rm lamp}}{\sigma T_{\rm disk}^{4}}\,
\frac{x}{1-e^{-x}},
\end{equation}
with $x=h\nu/kT_{\rm disk}$.
The right panel of Figure~\ref{fig:selfmap} shows this lamppost excess. Because an upper lamppost illuminates only the upper face of the disk, $\Delta B_\nu$ appears as a single bright sector.
The light-travel delay of a patch is
\begin{equation}
\label{eq:taudelay}
\tau_{\rm delay}(r,\phi)=\frac{D+\hat{\mathbf{k}}_{\rm obs}\cdot(\mathbf{r}_{\rm lamp}-\mathbf{r})}{c},
\end{equation}
with $D=|\mathbf{r}_{\rm lamp}-\mathbf{r}|$.
The transfer function is
\begin{equation}
\label{eq:tf_main}
\Psi(\tau|\lambda)=\frac{1}{\Delta f_\lambda}\iint_{\rm disk}
\Delta B_\lambda\,\mu_{\rm obs}\,
\delta\bigl(\tau-\tau_{\rm delay}\bigr)\,\mathrm{d}A,
\end{equation}
with $B_\lambda=(c/\lambda^{2})B_\nu$ and $\mu_{\rm obs}=\max(\mathbf{n}\cdot\hat{\mathbf{k}}_{\rm obs},0)$; here $\Delta f_\lambda=\iint\Delta B_\lambda\,\mu_{\rm obs}\,\mathrm{d}A$ so that $\int\Psi\,\mathrm{d}\tau=1$
In both the self-irradiation and the lamppost response, we account for shadowing by the warped disk \citep{Mummery2026}.

\begin{figure*}[t]
    \centering
    \includegraphics[width=\textwidth]{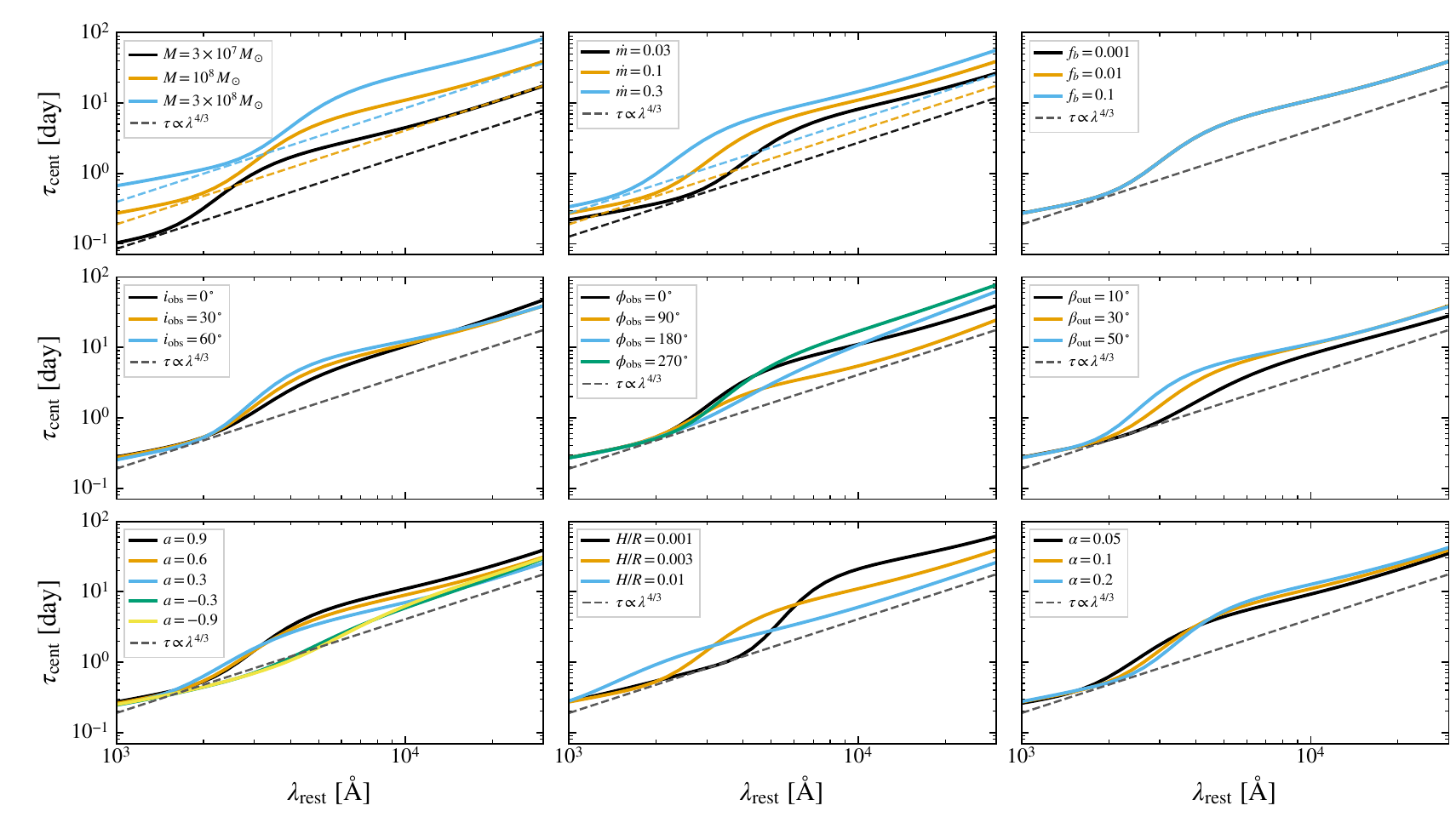}
    \caption{Centroid lag $\tau_{\rm cent}$ when one parameter is varied about the parameters in Table~\ref{tab:fid}. Dashed: flat disk $\tau\propto\lambda^{4/3}$ relation. Top: $M$, $\dot{m}$, and $f_b$. Middle: $i_{\rm obs}$, $\phi_{\rm obs}$, and $\beta_{\rm out}$. Bottom: $a$, $H/R$, and $\alpha$.}
    \label{fig:scans}
\end{figure*}
    
\begin{figure*}[t]
    \centering
    \includegraphics[width=\textwidth]{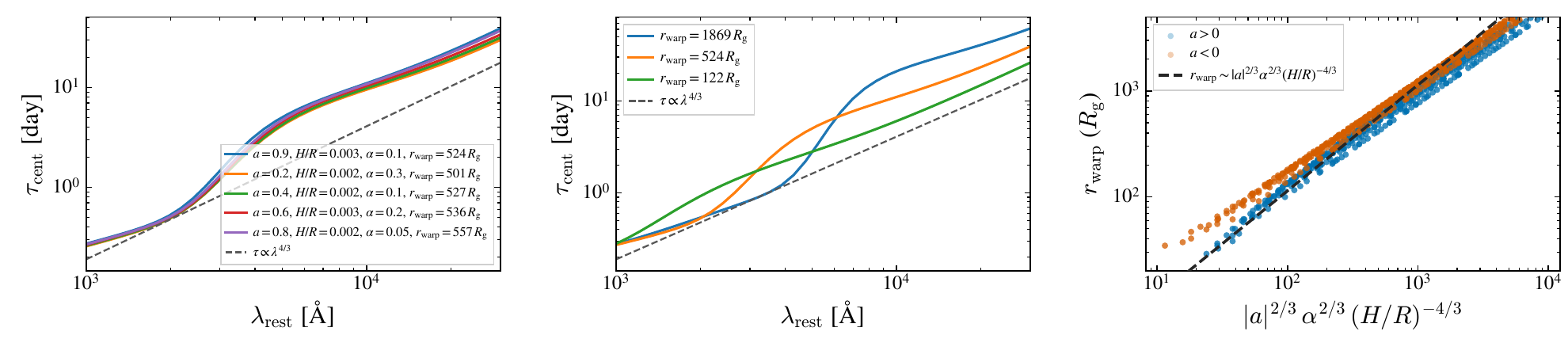}
    \caption{Left: self-irradiated $\tau_{\rm cent}$ at five $(a,H/R,\alpha)$ points with similar $r_{\rm warp}$.
    Middle: $\tau_{\rm cent}$ at different $r_{\rm warp}$.
    Right: scaling test of the steady $r_{\rm warp}$ versus $|a|^{2/3}\alpha^{2/3}(H/R)^{-4/3}$ on an $(a,\alpha,H/R,\beta_{\rm out})$ scan ($r_{\rm out}=10^{6}\Rg$). Blue: $a>0$; orange: retrograde $a<0$.}
    \label{fig:rwarp_li}
    \label{fig:degen}
\end{figure*}

\subsection{Lag Spectrum}
\label{sec:lag}
From $\Psi(\tau|\lambda)$ we obtain the centroid lag
\begin{equation}
\label{eq:taucent}
\tau_{\rm cent}(\lambda)=\int_0^{\infty}\tau\,\Psi(\tau|\lambda)\,{\rm d}\tau
\end{equation}
and the frequency-dependent lag from the Fourier phase (e.g., \citealt{Cackett2022}),
\begin{align}
\label{eq:psift}
\tilde\Psi(\nu|\lambda)&=\int_0^{\infty}\Psi(\tau|\lambda)\,e^{-2\pi i\nu\tau}\,{\rm d}\tau,\\
\label{eq:taunu}
\tau(\nu|\lambda)&=-\frac{1}{2\pi\nu}\,\arg\tilde\Psi(\nu|\lambda).
\end{align}
The left panel of Figure~\ref{fig:tf} shows $\Psi(\tau)$ at $\lambda_{\rm warp}$ for the fiducial warped disk (Table~\ref{tab:fid}), compared with a flat disk.
$\lambda_{\rm warp}$ is the Wien wavelength corresponding to the median disk temperature near $r_{\rm warp}$ ($\lambda_{\rm max}T=2.897\times10^{7}$~\AA~K)
The outer warp responds additionally at $\tau\gtrsim r_{\rm warp}/c$ for two reasons: (1) the upward-tilted sector is illuminated more effectively (right panel of Figure~\ref{fig:selfmap}), and (2) self-irradiation makes it hotter than in a flat disk (middle panel of Figure~\ref{fig:selfmap}).
This late contribution raises the centroid lag.
The middle panel of Figure~\ref{fig:tf} shows the corresponding $\tau(\nu)$ from Equations~(\ref{eq:psift})--(\ref{eq:taunu}). The frequency-dependent lag is not a simple rescaling of the flat-disk curve, because $\Psi(\tau)$ is multi-peaked due to the warp geometry.
The right panel of Figure~\ref{fig:tf} shows $\tau_{\rm cent}(\lambda)$. The flat disk closely follows the $\tau\propto\lambda^{4/3}$ relation. The warped disk develops a few times larger lags, departing from the flat-disk relation and ultimately reaching nearly $\propto\lambda^{4/3}$ at wavelengths beyond $\lambda_{\rm warp}$.

\subsection{Parameter Scans}
\label{sec:scans}

We vary one parameter at a time around the fiducial values in Table~\ref{tab:fid} and compare the centroid lag spectrum to the $\tau\propto\lambda^{4/3}$ relation (Figure~\ref{fig:scans}).
$M$ and $\dot{m}$ reshape the disk temperature profile (Equation~\ref{eq:fvisc}), so they move $\lambda_{\rm warp}$ and the overall lag amplitude.
The lamp brightness parameter $f_b$ barely changes $\tau_{\rm cent}(\lambda)$ as it is kept small so that lamppost irradiation remains a perturbation on the disk (Equation~\ref{eq:weight}).
Since the response is not axisymmetric, the viewing angles $(i_{\rm obs},\phi_{\rm obs})$ also modify the lag-spectrum shape.
Spin $a$, $H/R$, and $\alpha$ mainly set $r_{\rm warp}$; together with $\beta_{\rm out}$, these four parameters set the warp geometry, and therefore they shift both the wavelength where the lag spectrum leaves the flat-disk track and the lag amplitude.
$\tau(\lambda)$ is mainly sensitive to $r_{\rm warp}$ rather than to $a$, $H/R$, and $\alpha$ separately. Models that share $r_{\rm warp}$ produce nearly identical lag spectra (Figure~\ref{fig:degen}, left and middle).
The right panel of Figure~\ref{fig:rwarp_li} confirms Equation~(\ref{eq:li2013}) on an $(a,\alpha,H/R,\beta_{\rm out})$ scan.

\section{Applying the model to NGC~5548}
\label{sec:5548}

\begin{figure}[t]
\centering
\includegraphics[width=\columnwidth]{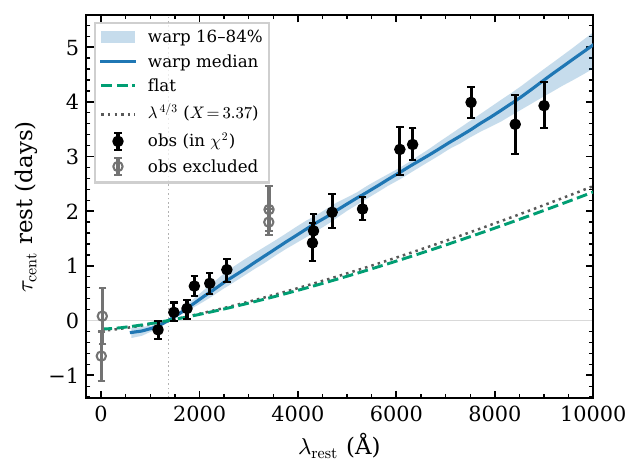}
\caption{Fitting the ICCF lags of NGC~5548 \citep{Fausnaugh2016}.
Rest-frame $\tau_{\rm cent}$ versus $\lambda_{\rm rest}$ (solid: median warp; shaded: 68\% credible band; dashed: flat disk; filled points enter $\chi^{2}$; open points are excluded).}
\label{fig:5548cont}
\end{figure}

\begin{figure*}[t]
\centering
\includegraphics[width=\textwidth]{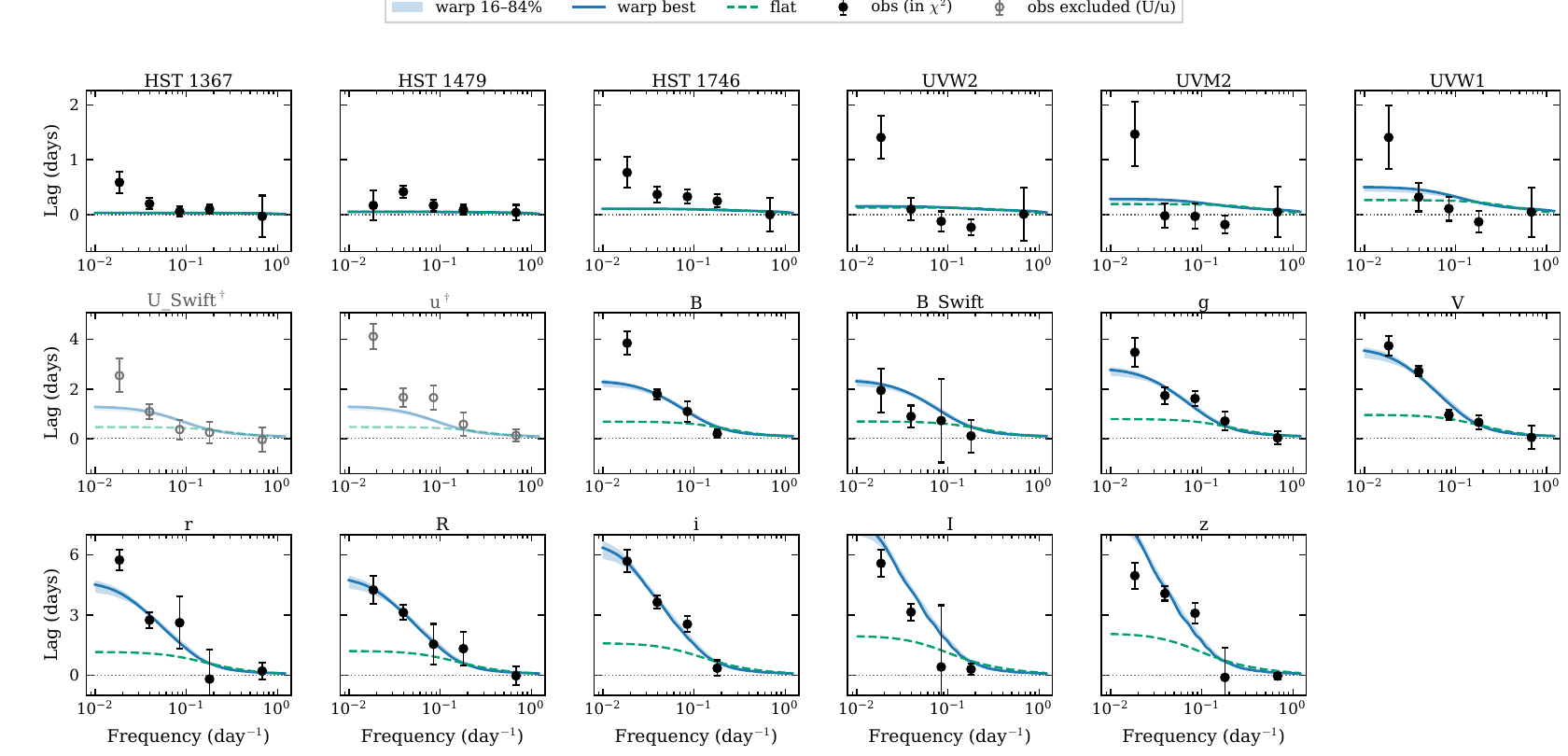}
\caption{Fitting the frequency-resolved lags of NGC~5548 \citep{Cackett2022}.}
\label{fig:5548freq}
\end{figure*}

We then test the model on the AGN~STORM monitoring of NGC~5548.
\citet{Fausnaugh2016} measured Swift and combined HST/Swift/ground-based inter-band continuum lags with the interpolated cross-correlation function (ICCF), finding $\tau\propto\lambda^{4/3}$ but with a normalization several times the thin-disk expectation.
\citet{Cackett2022} reanalyzed the same campaign in the Fourier domain and recovered frequency-resolved lags that are not readily explained by standard disk reprocessing alone.
We fit both centroid and frequency-resolved lags with the setup below.

\subsection{Inference Setup}
\label{sec:inference}

We adopt a Gaussian likelihood,
\begin{align}
\ln\mathcal{L}&=-\frac12\chi^{2}+\mathrm{const},\\
\chi^{2}&=\sum_{i}\left[\frac{\tau_{{\rm obs},i}-\tau_{{\rm mod},i}(\theta)}{\sigma_{i}}\right]^{2},
\end{align}
where the sum runs over the lag points from observations, and $\sigma_{i}$ are the published ICCF or frequency-bin uncertainties \citep{Fausnaugh2016,Cackett2022}.
X-ray bands, bands near Balmer jump, and reference bands with $\tau\equiv0$ are omitted from $\chi^{2}$.
The U/$u$ lags are left out because diffuse continuum can dominate there, so the disk-only fit is tested on the remaining bands.
We sample $\theta=(a,H/R,\alpha,\beta_{\rm out},i_{\rm obs},\phi_{\rm obs})$ with uniform priors on $a\in[-0.998,0.998]$, $i_{\rm obs}\in[0^\circ,85^\circ]$, $\beta_{\rm out}\in[0^\circ,30^\circ]$, and $\phi_{\rm obs}\in[0^\circ,360^\circ]$, and log-uniform priors on $H/R\in[10^{-3},10^{-2}]$ and $\alpha\in[0.05,0.2]$.
$\beta_{\rm out}$ is capped at $30^\circ$ to remain in the mildly warped regime.
We fix $M=5.2\times10^{7}\,\Msun$ and $\dot{m}=L_{\rm bol}/L_{\rm Edd}=0.1$ \citep{Fausnaugh2016}. We also set $f_b=0.01$, $h_s=10\,\Rg$, and $r_{\rm out}=10^{6}\Rg$ since they barely affect the lag spectrum.
Because $\tau(\lambda)$ depends primarily on $r_{\rm warp}$ rather than on $a$, $H/R$, and $\alpha$ separately (Section~\ref{sec:scans}), there are effectively four parameters to be reported: $(r_{\rm warp},\beta_{\rm out},i_{\rm obs},\phi_{\rm obs})$.

The disk response is computed on a $700\times72$ $(r,\phi)$ disk grid.
Self-irradiation is evaluated on a $48\times24$ grid and interpolated onto the $700\times72$ disk grid.
These configurations introduce $\sim1\%$ systematic errors in the lags.
We sample the posterior with \texttt{emcee} \citep{ForemanMackey2013} using 10000 steps and 36 walkers, discard the first half of the steps as burn-in.
Reported uncertainties are 68\% credible intervals (16th and 84th percentiles).
When the posterior piles up against an upper prior bound ($\beta_{\rm out}=30^\circ$ or $i_{\rm obs}=85^\circ$), we report only a lower limit at the 16th percentile.
We report a median or a lower limit only when $\le 30\%$ of the prior overlaps the posterior.
For $r_{\rm warp}$, this prior is that induced by $a$, $H/R$, and $\alpha$.


\subsection{Inter-band Lag}
\label{sec:lagspectra}

We first fit the ICCF lag spectrum of NGC~5548 \citep{Fausnaugh2016}.
Figure~\ref{fig:5548cont} shows the fitted lag spectrum.
The posterior is shown in Appendix~\ref{app:mcmc}.
The warped disk brings the lags into agreement with the data ($\chi^{2}=14.7$ for 15 data points), while a flat disk still shows a size problem.
The median $\tau_{\rm obs}/\tau_{\rm theory}$ over optical bands ($\lambda_{\rm rest}>4000$~\AA) is near unity for the model, versus $\approx2.59$ for a flat disk.
We find $r_{\rm warp}=135^{+84}_{-45}\,\Rg$ and $\phi_{\rm obs}=319^{+32}_{-50}\,{}^\circ$; $\beta_{\rm out}$ and $i_{\rm obs}$ remain unconstrained.

\subsection{Frequency-dependent Lags}
\label{sec:5548freqlags}

We next fit the frequency-resolved lags of NGC~5548 \citep{Cackett2022}.
The lags are measured versus HST~1158~\AA\ in five temporal-frequency bins.
Figure~\ref{fig:5548freq} shows the fitted lags.
The posterior is shown in Appendix~\ref{app:mcmc}.
The model captures the overall frequency dependence ($\chi^{2}=150.9$ for 71 lag points, compared with $\chi^{2}=721.4$ for a flat disk).
A relatively large residual remains in the lowest-frequency bin ($\lesssim 0.025~\rm{day}^{-1}$; Section~\ref{sec:blr}).
The frequency-resolved lags constrain the system much more tightly than the ICCF lags.
We find $r_{\rm warp}=276^{+62}_{-49}\,\Rg$, with $\beta_{\rm out}\gtrsim26^\circ$, $i_{\rm obs}=57^{+4}_{-5}\,{}^\circ$, and $\phi_{\rm obs}=201^{+6}_{-6}\,{}^\circ$.



\section{Discussion}
\label{discussion}

Section~\ref{sec:5548} shows how a self-irradiated warp accounts for the continuum size problem in NGC 5548.
We next consider alternative interpretations, in particular the contribution of diffuse continuum from the broad-line region.
We then compare the constraints on the warp geometry from the ICCF and frequency-resolved fits.
Finally, we apply the same inference to other continuum campaigns.

\subsection{Alternative interpretations}
\label{sec:blr}
\label{sec:alternatives}

\begin{figure}[]
\centering
\includegraphics[width=\columnwidth]{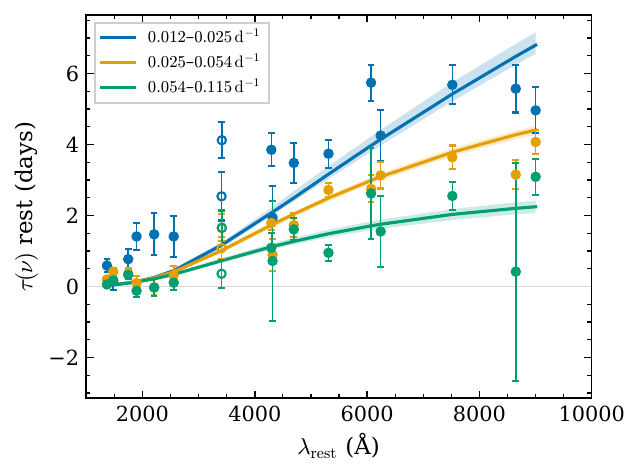}
\caption{Frequency-resolved lags of NGC~5548 in the three lowest frequency bins \citep{Cackett2022}, using the posterior of Figure~\ref{fig:5548freq}.}
\label{fig:5548freq_lambda}
\end{figure}

Diffuse continuum from the broad-line region can contribute to the optical lags \citep[e.g.,][]{Korista2001,KoristaGoad2019}.
Because that gas lies outside the optical disk, its response adds a delayed component to the continuum transfer function $\Psi(\tau)$.
Frequency-resolved lags distinguish a multi-peaked $\Psi(\tau)$ from a single-peaked response that has merely been stretched in time.
A simply enlarged disk stretches a single peak and therefore underpredicts the lowest-frequency lags while overpredicting those at the highest frequencies \citep{Cackett2022}.
A compact disk plus a more extended BLR-like reprocessor instead places extra power at longer delays, which raises $\tau(\nu)$ mainly at low frequencies without the same high-frequency excess.
Frequency-resolved lags in other sources also show much longer delays at low frequencies, implying an extended reprocessor in addition to the disk \citep{Lewin2023,Lewin2024}.
Some disk models have also been compared with frequency-resolved lags.
For example, the CHAR model reproduces those of NGC 5548 and Mrk 335, and its prediction for Mrk 817 agrees with the later measurement \citep{Chen2024CHAR,Chen2024RNAAS}.

Figure~\ref{fig:5548freq_lambda} shows that, in the bands retained in $\chi^{2}$, the warped disk follows the mid- and high-frequency lags above $0.025~{\rm day}^{-1}$.
The U/$u$ bands are omitted from that comparison (Section~\ref{sec:inference}), and diffuse continuum can still dominate those lags; within the fitted bands, a residual remains in the lowest-frequency bin ($\lesssim 0.025~{\rm day}^{-1}$), mainly near $2000$~\AA, where the observed lags approach $\sim 2$~days while the model and the higher-frequency data stay close to zero.

Although the warp can supply a multi-peaked disk response that accounts for the mid- and high-frequency structure; the residual at the lowest frequencies still points to an additional, more extended peak, most naturally identified with BLR diffuse continuum.
It is also worth noting that, because the inner disk remains aligned and nearly flat, lag excess from warp does not always reach the $u$ band or shorter wavelengths (Figure~\ref{fig:scans}), while diffuse continuum from the broad-line region is observed as excess lags around the Balmer jump and into the near-ultraviolet \citep{Edelson2015,KoristaGoad2019}.
The warp therefore cannot fully replace that contribution.
A joint disk--BLR model would be needed to test this and to quantify the contributions.

\subsection{Other Continuum Campaigns}
\label{sec:othersources}

\begin{figure*}[]
    \centering
    \includegraphics[width=0.24\textwidth]{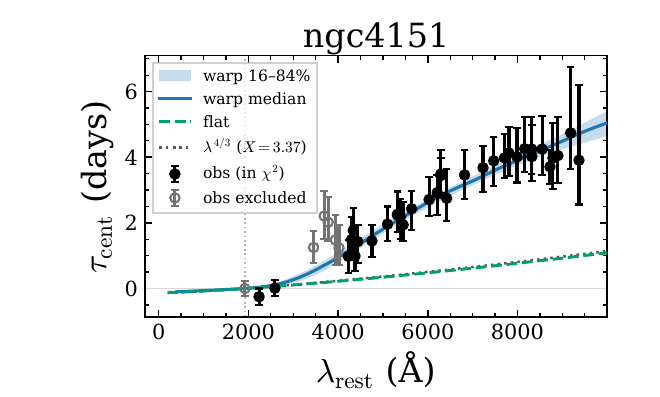}\hfill
    \includegraphics[width=0.24\textwidth]{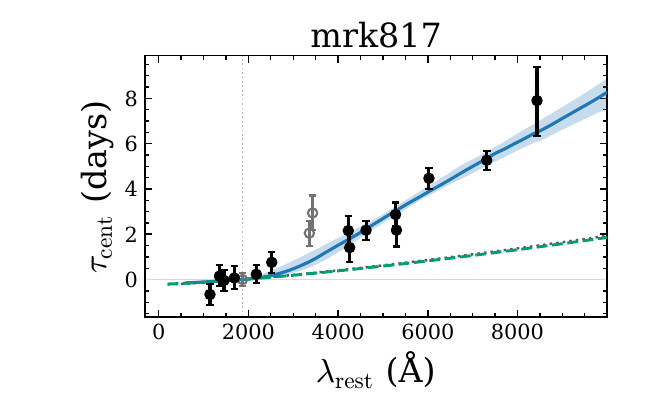}\hfill
    \includegraphics[width=0.24\textwidth]{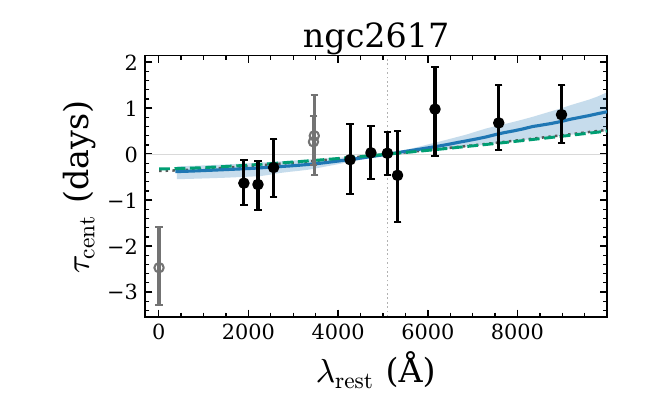}\hfill
    \includegraphics[width=0.24\textwidth]{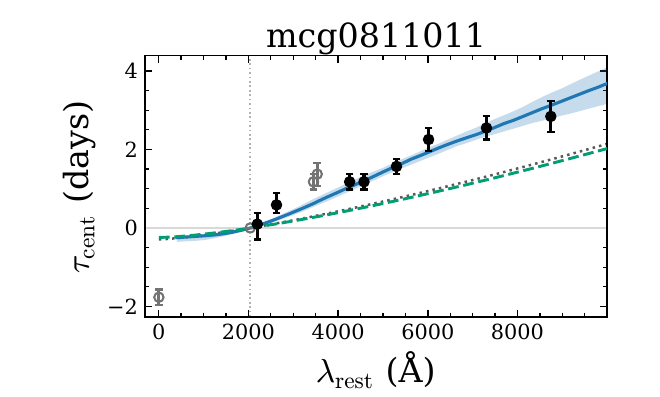}\\[0.25em]
    \includegraphics[width=0.24\textwidth]{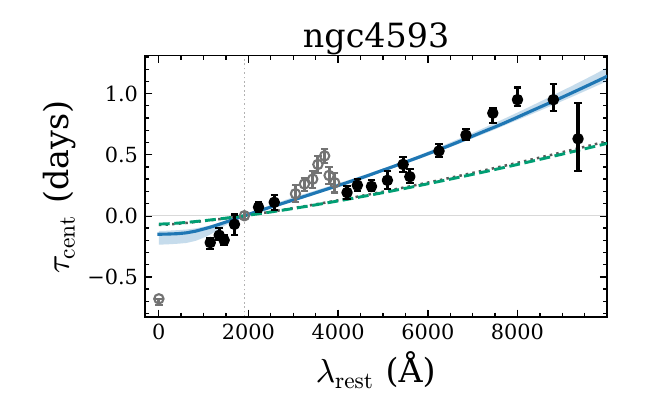}\hfill
    \includegraphics[width=0.24\textwidth]{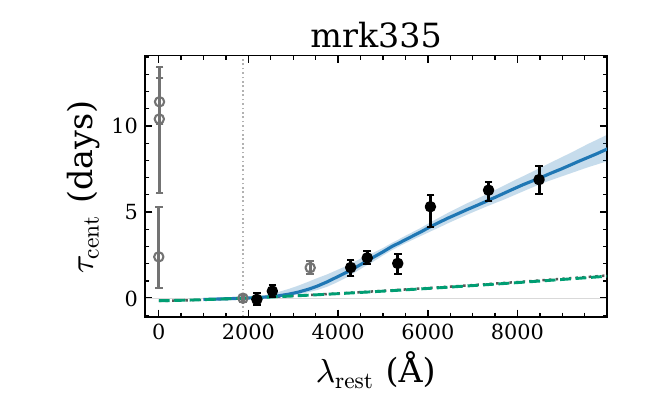}\hfill
    \includegraphics[width=0.24\textwidth]{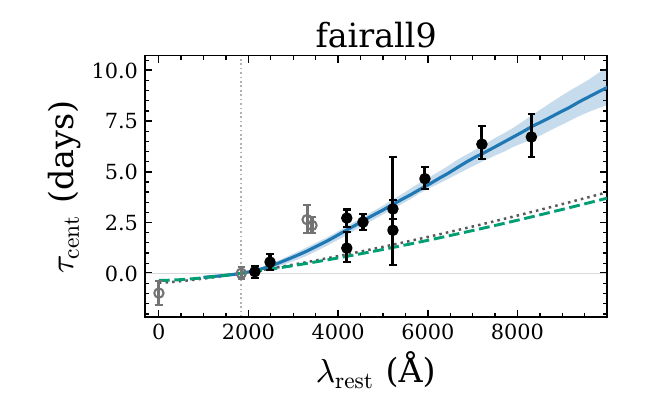}\hfill
    \includegraphics[width=0.24\textwidth]{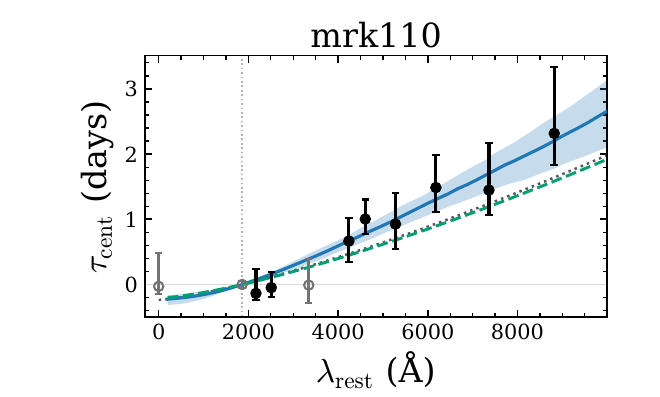}\\[0.25em]
    \includegraphics[width=0.24\textwidth]{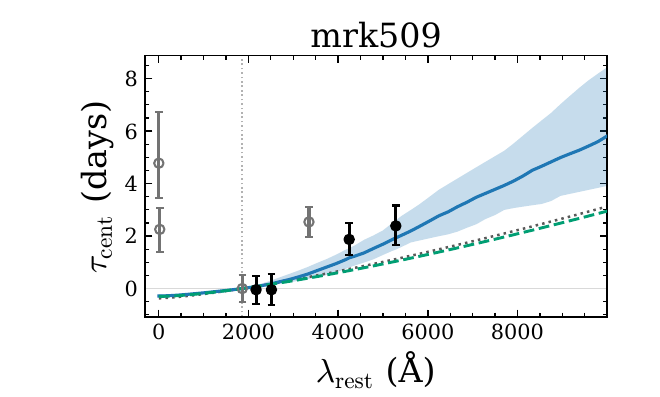}\hfill
    \includegraphics[width=0.24\textwidth]{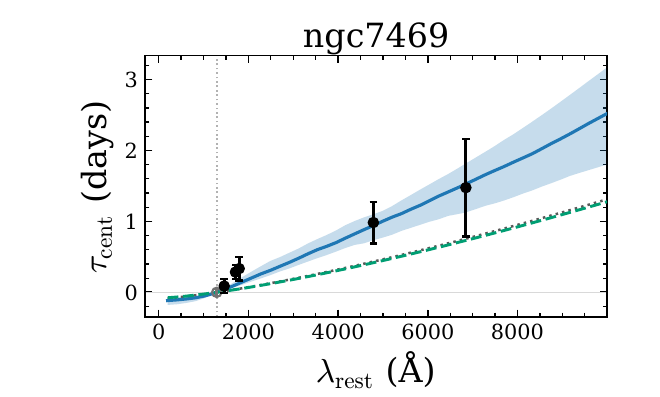}\hfill
    \phantom{\includegraphics[width=0.24\textwidth]{figures/mcmc/ngc4151_overlay_posterior.pdf}}\hfill
    \phantom{\includegraphics[width=0.24\textwidth]{figures/mcmc/ngc4151_overlay_posterior.pdf}}
    \caption{Rest-frame $\tau_{\rm cent}$ versus $\lambda_{\rm rest}$ for the ten campaigns in Table~\ref{tab:others} after NGC~5548.
    }
    \label{fig:overlays}
\end{figure*}

We also apply the same inference pipeline to published intensive campaigns with multi-band ICCF lags (Figure~\ref{fig:overlays}).
The results are listed in Table~\ref{tab:others}.
For most sources the warped fit brings the optical $\tau_{\rm obs}/\tau_{\rm theory}$ near unity (typically from flat-disk values of $\sim2$--$5$) with a sufficiently small $\chi^{2}/n$, so the continuum size problem is largely absorbed without fine-tuning.
NGC~4151, Mrk~817, MCG~$+$08$-$11$-$11, Fairall~9, and NGC~7469 are clear examples.
Mrk~110 is intermediate: the flat-disk lag excess is mild ($\sim 1.5$), the warped fit is consistent with unity, and the two models are hard to tell apart.

A few campaigns return reportable geometric constraints under the cuts of Section~\ref{sec:inference} (Table~\ref{tab:others}; Appendix~\ref{app:mcmc}).
NGC~4151 constrains the angles, with $\beta_{\rm out}\gtrsim23^{\circ}$, $i_{\rm obs}\gtrsim69^{\circ}$, and $\phi_{\rm obs}={313}^{+43}_{-40}\,{}^\circ$; its $r_{\rm warp}$ posterior is relatively narrow ($331^{+218}_{-108}\,\Rg$) but still sits near the center of the induced prior, so we omit that median from the table.
Mrk~817 yields a reported $\phi_{\rm obs}={277}^{+56}_{-40}\,{}^\circ$.
Fairall~9 constrains the warp radius $r_{\rm warp}$ ($122^{+103}_{-60}\,\Rg$).

Mrk~335 is a clear extreme: the lag ratio is originally $\tau_{\rm obs}/\tau_{\rm theory}\sim6$, so the warped-disk model pushes all parameters toward their extremes.
$r_{\rm warp}$ piles up against the upper end of the induced prior.
$i_{\rm obs}$ and $\beta_{\rm out}$ likewise pile up against their prior upper limits (Appendix~\ref{app:mcmc}).
The inferred $\phi_{\rm obs}\sim270^{\circ}$ places the responsive sector and the observer on opposite sides of the central black hole (the sector is at $\phi\sim90^{\circ}$, see the right panel of Figure~\ref{fig:selfmap}), yielding the longest light-travel delays possible (Equation~\ref{eq:taudelay}).

Several sources are only partly improved in $\chi^{2}/n$ or in $\tau_{\rm obs}/\tau_{\rm theory}$.
NGC~2617 gives $\tau_{\rm obs}/\tau_{\rm theory}=1.37$ (from $2.52$), and both the warped and flat models are acceptable in $\chi^{2}/n$ ($0.20$ and $0.34$).
For Mrk~509 the lag ratio improves only from $2.52$ to $1.42$, possibly due to the sparse sampling and comparatively large lag uncertainties.
NGC~4593 reaches a near-unity lag ratio ($0.90$ versus $1.78$) but with a large $\chi^{2}/n=2.85$.

Across the sample, a self-irradiated warp can absorb the continuum size problem in the best-sampled campaigns without fine-tuning.
The model is flexible enough that $r_{\rm warp}$ is usually poorly constrained by centroid lags alone.
Given this flexibility and the systematic underestimate of $r_{\rm warp}$ by ICCF lags (see Section~\ref{sec:rwarp}), constraining $r_{\rm warp}$ with ICCF lags does not seem feasible.
Frequency-resolved data are required to better constrain $r_{\rm warp}$.

We also note that, besides the campaign of \citet{Feng2026} used here, continuum lags of NGC~4151 have been measured and studied at other epochs \citep{Edelson2017,Zhou2025,Papoutsis2026}.
These measurements show that the continuum lags of NGC 4151 vary between epochs, while the luminosity of this source also changes substantially.
We suggest that this may reflect a perturbation of the warp structure on timescales of years \citep{Peng2025}.

\begin{deluxetable*}{lccccccccccc}
    \tabletypesize{\scriptsize}
    \tablewidth{0pt}
    \tablecaption{Continuum campaigns: adopted $M$ and $\dot{m}$, and posterior summaries.
    \label{tab:5548}
    \label{tab:others}
    \label{tab:app_angles}}
    \tablehead{
    \colhead{Source} &
    \colhead{$z$} &
    \colhead{$M$} &
    \colhead{$\dot{m}$} &
    \colhead{$r_{\rm warp}$} &
    \colhead{$\beta_{\rm out}$} &
    \colhead{$i_{\rm obs}$} &
    \colhead{$\phi_{\rm obs}$} &
    \multicolumn{2}{c}{$\chi^{2}/n$} &
    \multicolumn{2}{c}{$\tau_{\rm obs}/\tau_{\rm theory}$} \\[-2pt]
    \colhead{} &
    \colhead{} &
    \colhead{($10^{7}\,\Msun$)} &
    \colhead{} &
    \colhead{($\Rg$)} &
    \colhead{(deg)} &
    \colhead{(deg)} &
    \colhead{(deg)} &
    \colhead{warp} &
    \colhead{flat} &
    \colhead{warp} &
    \colhead{flat}
    }
    \startdata
    NGC~5548 & 0.0172 & 5.2 & 0.1 & $135^{+84}_{-45}$ & \nodata & \nodata & $319^{+32}_{-50}$ & 0.98 & 17.6 & 0.93 & 2.59 \\
    NGC~5548 (freq.) & 0.0172 & 5.2 & 0.1 & $276^{+62}_{-49}$ & $\gtrsim26$ & $57^{+4}_{-5}$ & $201^{+6}_{-6}$ & 2.12 & 10.2 & \nodata & \nodata \\
    NGC~4151 & 0.00332 & 4.27 & 0.017 & \nodata & $\gtrsim23$ & $\gtrsim69$ & $313^{+43}_{-40}$ & 0.25 & 11.6 & 1.04 & 5.43 \\
    Mrk~817 & 0.0315 & 3.85 & 0.1 & \nodata & \nodata & \nodata & $277^{+56}_{-40}$ & 0.58 & 16.3 & 0.98 & 4.49 \\
    NGC~2617 & 0.0142 & 3.24 & 0.01 & \nodata & \nodata & \nodata & \nodata & 0.20 & 0.34 & 1.37 & 2.52 \\
    MCG~$+$08$-$11$-$11 & 0.0205 & 8.4 & 0.03 & \nodata & \nodata & \nodata & \nodata & 0.55 & 12.5 & 1.01 & 2.25 \\
    NGC~4593 & 0.0087 & 0.763 & 0.081 & \nodata & \nodata & \nodata & \nodata & 2.85 & 15.2 & 0.90 & 1.78 \\
    Mrk~335 & 0.0258 & 2.6 & 0.07 & $872^{+424}_{-274}$ & $\gtrsim21$ & \nodata & $286^{+38}_{-36}$ & 0.96 & 27.4 & 1.09 & 6.75 \\
    Fairall~9 & 0.047 & 25.5 & 0.02 & $122^{+103}_{-60}$ & \nodata & \nodata & \nodata & 0.54 & 12.7 & 0.95 & 2.53 \\
    Mrk~110 & 0.0355 & 2 & 0.4 & \nodata & \nodata & \nodata & \nodata & 0.38 & 1.03 & 1.02 & 1.47 \\
    Mrk~509 & 0.0341 & 11.2 & 0.05 & \nodata & \nodata & \nodata & \nodata & 0.48 & 1.81 & 1.42 & 2.52 \\
    NGC~7469 & 0.0164 & 0.9 & 0.5 & \nodata & \nodata & \nodata & \nodata & 1.04 & 2.92 & 1.01 & 2.19 \\
    \enddata
    \tablecomments{
    Reporting follows Section~\ref{sec:inference}.
    NGC~5548 (freq.) is the frequency-resolved fit \citep{Cackett2022}; $\tau_{\rm obs}/\tau_{\rm theory}$ is not reported for that row.
    RM references: NGC~5548 \citep{Fausnaugh2016}; NGC~4151 \citep{Feng2026}; Mrk~817 \citep{Montano2026}; NGC~2617 \citep{Fausnaugh2018}; MCG~$+$08$-$11$-$11 \citep{Kynoch2025}; NGC~4593 \citep{Cackett2018}; Mrk~335 \citep{Kara2023}; Fairall~9 \citep{HernandezSantisteban2020}; Mrk~110 \citep{Vincentelli2021}; Mrk~509 \citep{Edelson2019}; NGC~7469 \citep{Pahari2020}.
    We also examined Ark~120 \citep{Lobban2020}; with comparatively large uncertainties, it provides little constraint on the model, and we omit it from the sample shown here.
    For NGC~7469 we do not use the Swift lags of \citet{Pahari2020} because they are measured relative to X-rays.
    $\tau_{\rm obs}/\tau_{\rm theory}$ is the ratio over the optical bands with $\lambda_{\rm rest}>4000$~\AA.
    }
\end{deluxetable*}

\subsection{Constraints on Warp Geometry}
\label{sec:rwarp}

Table~\ref{tab:5548} shows that the ICCF fit returns a smaller $r_{\rm warp}$ than the frequency-resolved fit for NGC~5548.
This is because the ICCF measures a driving-power--weighted average of $\tau(\nu)$ and therefore under-represents the centroid lag $\tau_{\rm cent}$ of the transfer function, which equals $\tau(\nu\to 0)$.
The ICCF $r_{\rm warp}$ should therefore be read as biased low.
The frequency-resolved lags constrain $r_{\rm warp}$ tightly because they capture the multi-peaked structure of the warped-disk transfer function (left and middle panels of Figure~\ref{fig:tf}), which a single centroid lag does not.
The present sample is also insufficient to investigate whether the physical warp radius is related to the black hole mass or the accretion rate.

The two fits for NGC~5548 also disagree in $\phi_{\rm obs}$ (${319}^{+32}_{-50}\,{}^\circ$ versus ${201}^{+6}_{-6}\,{}^\circ$), so $\phi_{\rm obs}$ is not well constrained.
Most of the reported $\phi_{\rm obs}$ for ICCF fit lie near $270^\circ$ and well away from $90^\circ$ (Table~\ref{tab:others} and Appendix~\ref{app:mcmc}).
That is because, for large $\beta_{\rm out}$ and $i_{\rm obs}$, $\phi_{\rm obs}=90^\circ$ places the observer nearly edge-on to the outer disk (right panel of Figure~\ref{fig:structure}) and along the azimuth of the responsive sector (right panel of Figure~\ref{fig:selfmap}).
That geometry produces the shorter light-travel delays in the $\phi_{\rm obs}$ panel of Figure~\ref{fig:scans}, so the longer observed lags disfavor $\phi_{\rm obs}\sim90^\circ$.

The ICCF lags leave $\beta_{\rm out}$ and $i_{\rm obs}$ unconstrained, which follows from the one-parameter scans in Figure~\ref{fig:scans}.
Varying $i_{\rm obs}$ only slightly moves $\tau_{\rm cent}(\lambda)$.
$\beta_{\rm out}$ changes the lag spectrum mainly near $3000$~\AA ~but the $u$-band points are omitted from $\chi^{2}$ (open symbols in Figure~\ref{fig:5548cont}), so the wavelengths that carry most of the $\beta_{\rm out}$ signal are not used in the fit.

Hydrodynamical and GRMHD simulations show that large misalignments can tear the disk into independently precessing rings \citep[e.g.,][]{Nixon2012,Dogan2018,Liska2019,Raj2021,Kaaz2023}.
Disk tearing has also been proposed to power changing-look active galactic nuclei \citep{Kaaz2025}.
Continuum reverberation of such broken disks may be explored in the future.

Reverberation mapping has also been studied in black hole binaries, where X-ray reverberation lags depend on both the vertical extent of the corona \citep{Zhan2025} and the radial distribution of the reflected emission \citep{You2026}.
Warped disks are also present in such systems \citep{Fragile2001,Martin2008,Tremaine2014}, and modify the temperature profile of the disk \citep{Speicher2025}.
The present approach to warped-disk reverberation may therefore also be applied to reverberation mapping in black hole binaries in the future.

\section{Conclusions}
\label{sec:conclusions}
Bardeen-Petterson warped disks are expected to exist when gas supplied from galactic scales is misaligned with the spin of the supermassive black hole.
The temperature distribution of a warped disk differs from that of a flat disk because of self-irradiation.
In this paper, we have studied how continuum reverberation mapping probes this temperature distribution.

We have calculated how a self-irradiated Bardeen--Petterson warped disk responds to lamppost driving.
Outside the warp radius, a sector of the disk is illuminated more directly, and self-irradiation also makes the outer disk hotter than in a flat disk.
The resulting continuum lags are typically $\sim 2$--$3$ times those of a standard flat disk, while still following $\tau\propto\lambda^{4/3}$ at $\lambda\gtrsim\lambda_{\rm warp}$.

Applied to NGC~5548, a warped disk brings the optical $\tau_{\rm obs}/\tau_{\rm theory}$ near unity and captures the overall frequency dependence of the lags, with a residual at $\lesssim 0.025~{\rm day}^{-1}$, which may indicate a BLR contribution.
Excluding bands near the Balmer jump, the $\tau_{\rm obs}/\tau_{\rm theory}$ ratios are near unity for most of the intensive continuum campaigns, typically without fine-tuning the parameters.
Mrk~335 is an exception, where the large observed lags push the model to the edge of the prior volume.
Frequency-resolved lags can tightly constrain the warp radius, whereas ICCF centroid lags alone generally cannot.



Forthcoming Legacy Survey of Space and Time (LSST) Deep Drilling Fields will greatly increase the number of continuum lag measurements \citep{Brandt2018,Yu2020,Kovacevic2022,PozoNunez2023}.
A natural next step is to jointly constrain the disk and BLR contributions and break degeneracies \citep[e.g.,][]{Jung2026}.
Long-term monitoring on timescales of years can also test changes in the warp geometry if the warp is perturbed.

\label{sec:conclusions-end}

\begin{acknowledgments}
We thank Mou-Yuan Sun, Yan-Rong Li, Pu Du, Ye-Jing Zhan and Rui-Xiang Hu for helpful and inspiring discussions. B. Y. is supported by Natural Science Foundation of China (NSFC) Grants No. 12322307, No. 12361131579, and No. 12273026; by the Fundamental Research Funds for the Central Universities; by Xiaomi Foundation/Xiaomi Young Talents Program; the data analysis in this paper have been done on the supercomputing system in the Supercomputing Center of Wuhan University. H.C.F. acknowledge support from the NSFC (Nos. 12573021, 12633003, 12373018), Yunnan Fundamental Research Projects (Grant No. 202601CK070011).
\end{acknowledgments}

\clearpage
\appendix
\section{Posterior Corners}
\label{app:mcmc}

\begin{figure*}[b]
\centering
\includegraphics[width=0.45\textwidth]{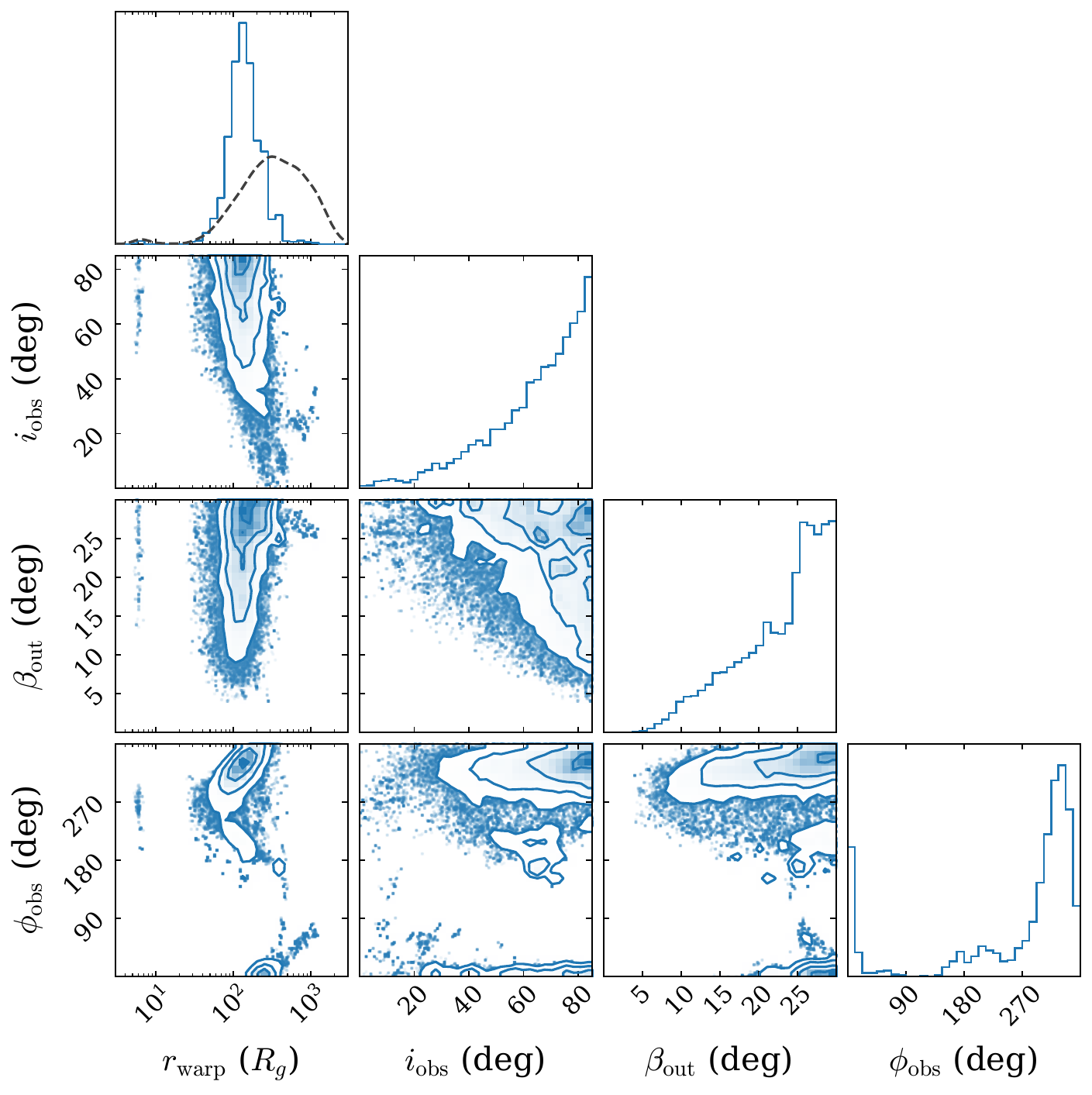}\hfill
\includegraphics[width=0.45\textwidth]{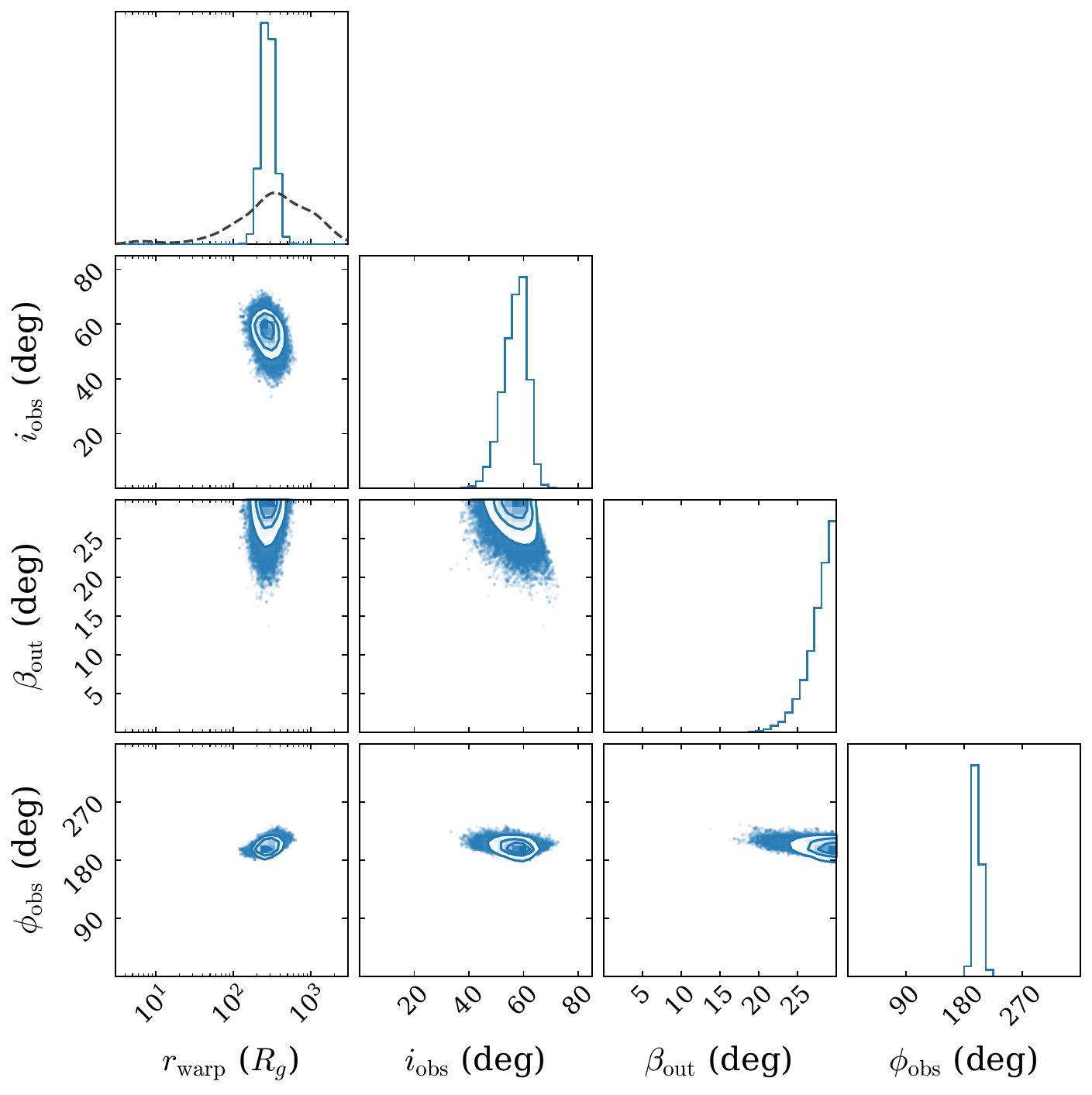}
\caption{Posterior on $(r_{\rm warp},i_{\rm obs},\beta_{\rm out},\phi_{\rm obs})$ for NGC~5548.
Left: ICCF lag fit (Figure~\ref{fig:5548cont}).
Right: frequency-resolved lag fit (Figure~\ref{fig:5548freq}).
Dashed: induced $r_{\rm warp}$ prior from the warp equation under the $(a,H/R,\alpha)$ prior.}
\label{fig:5548corners}
\label{fig:5548cont_corner}
\label{fig:5548freq_corner}
\end{figure*}

\begin{figure*}[b]
\centering
\includegraphics[width=0.45\textwidth]{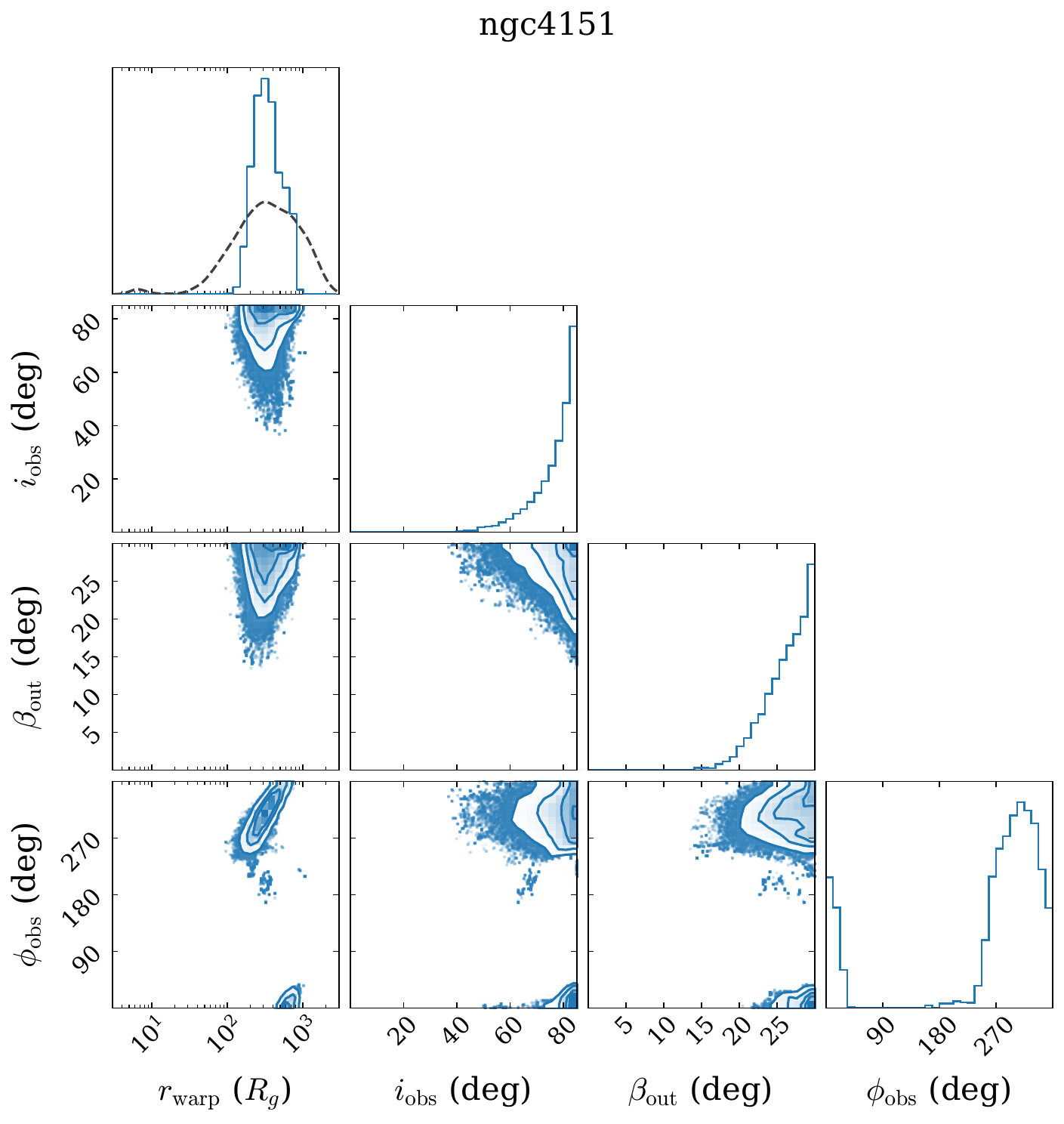}\hfill
\includegraphics[width=0.45\textwidth]{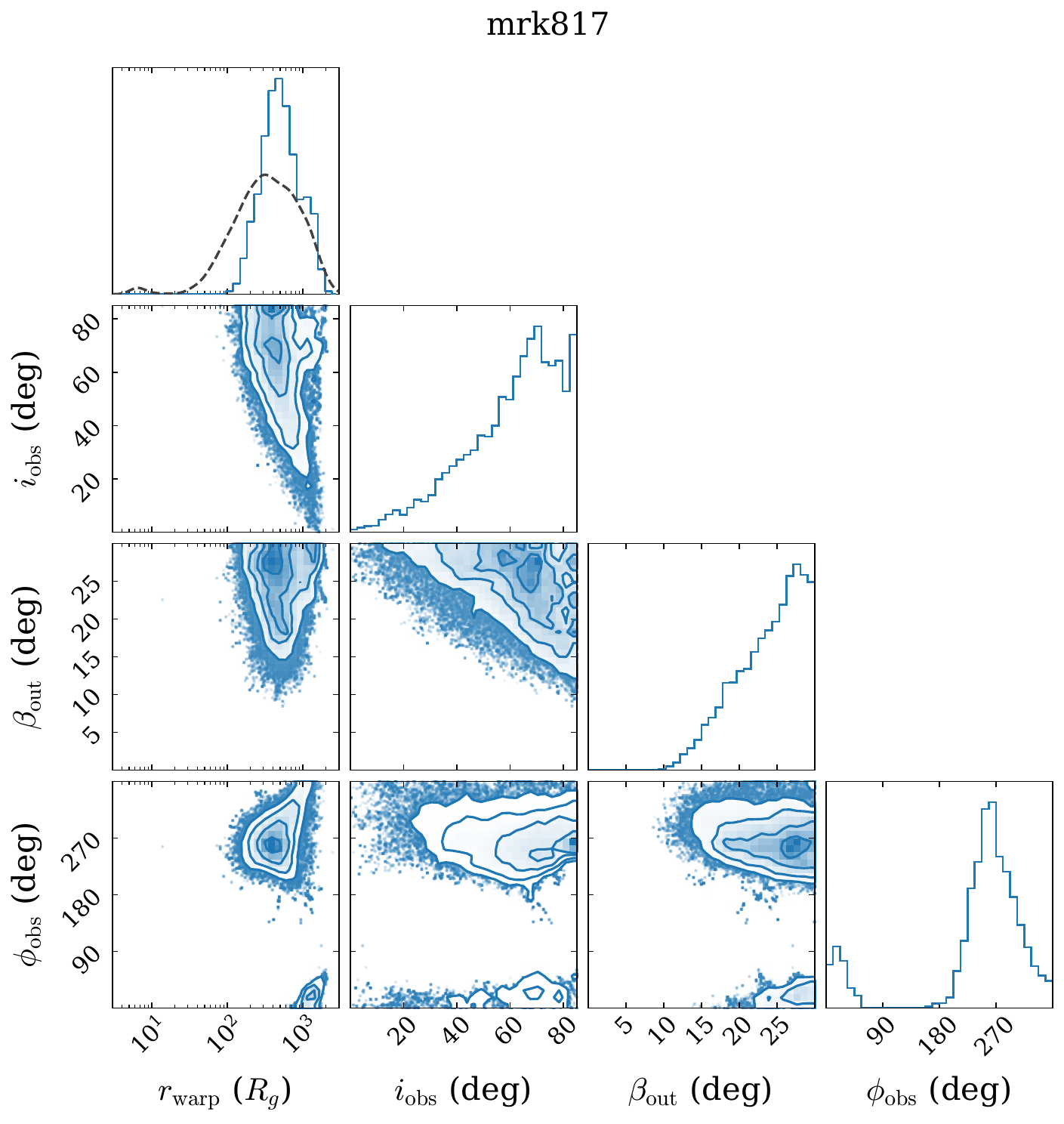}
\caption{Posterior on $(r_{\rm warp},i_{\rm obs},\beta_{\rm out},\phi_{\rm obs})$ for the Table~\ref{tab:others} campaigns.}
\label{fig:corners}
\end{figure*}

\begin{figure*}[]
\centering
\includegraphics[width=0.45\textwidth]{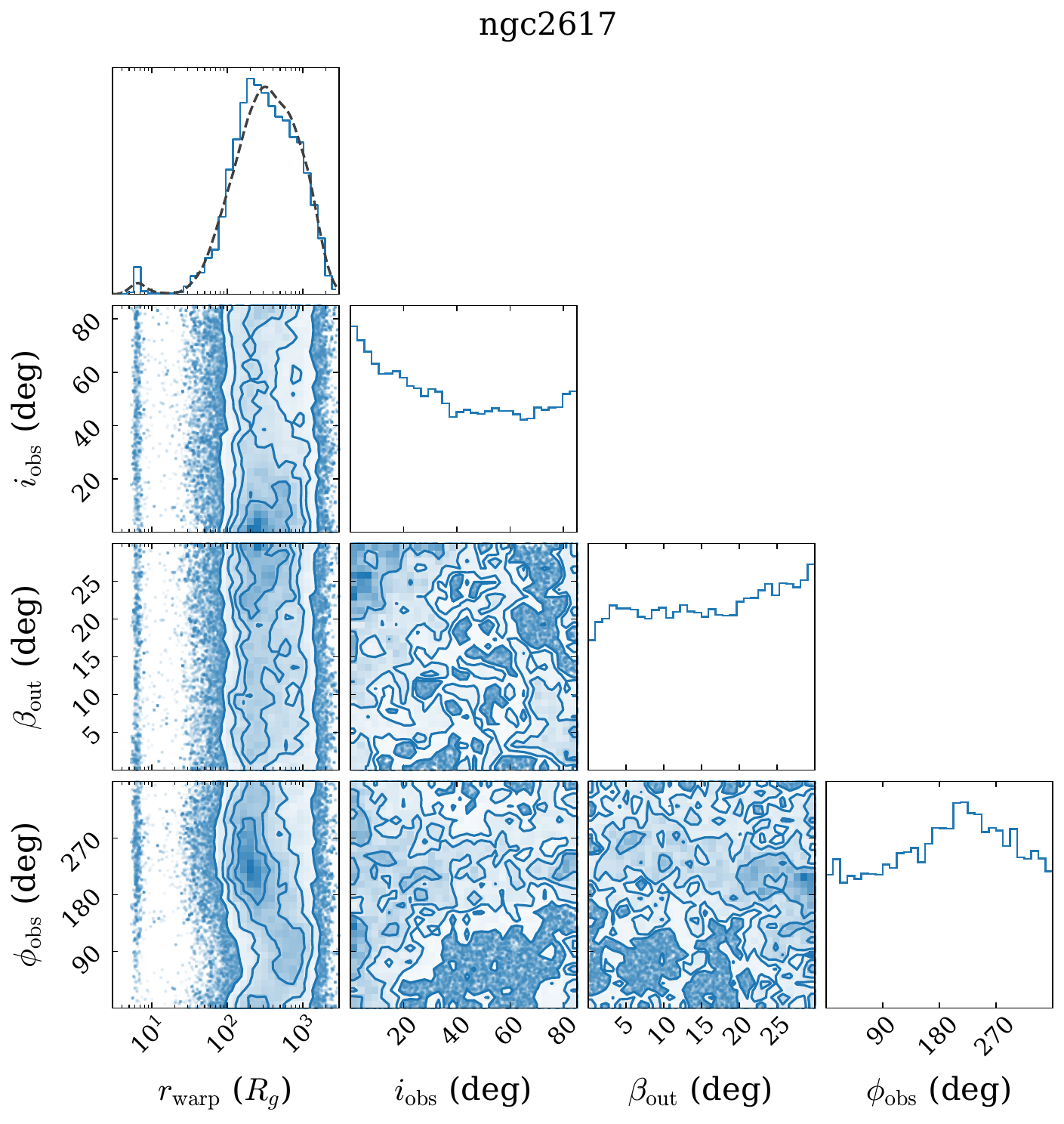}\hfill
\includegraphics[width=0.45\textwidth]{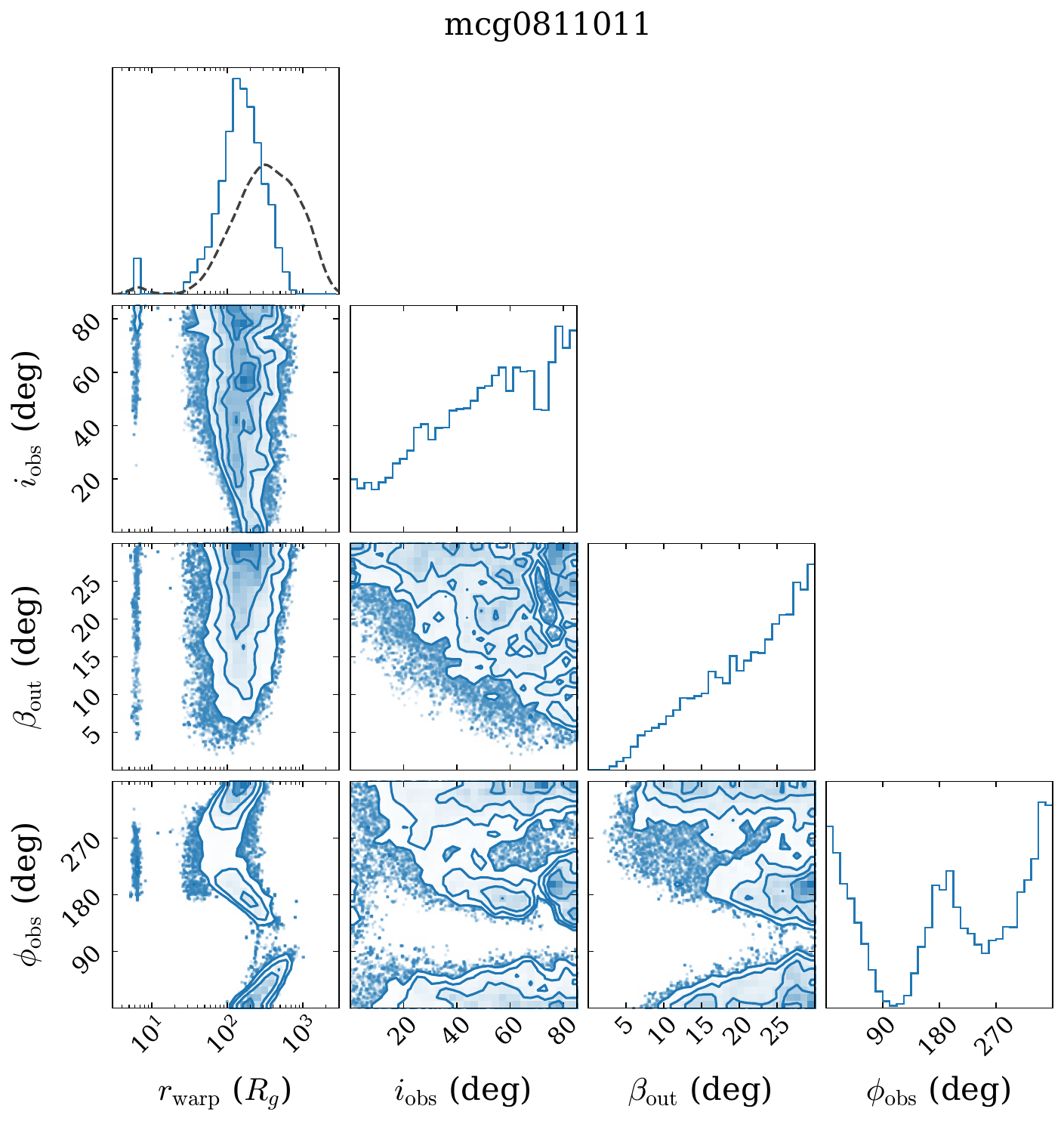}\\[0.35em]
\includegraphics[width=0.45\textwidth]{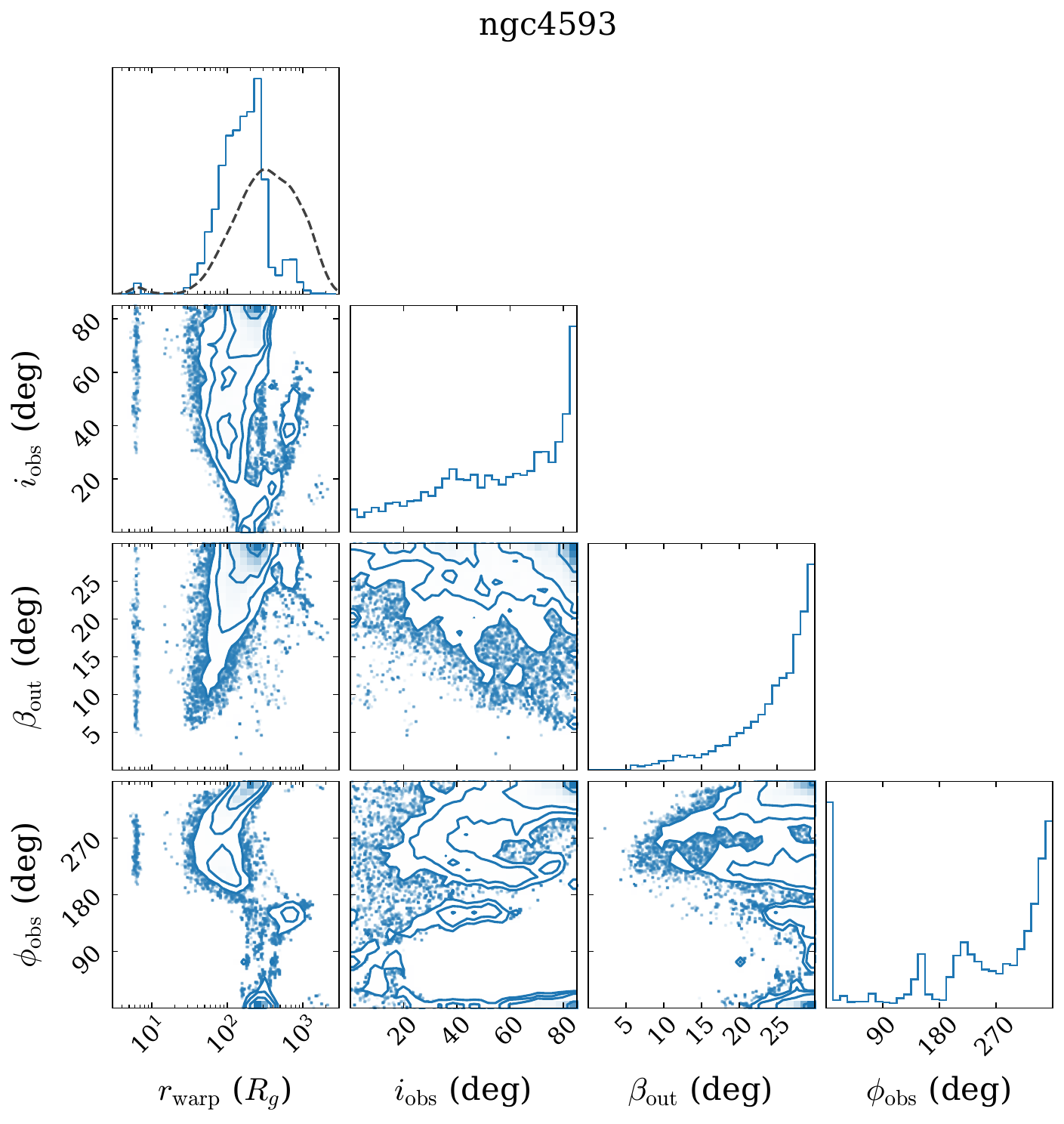}\hfill
\includegraphics[width=0.45\textwidth]{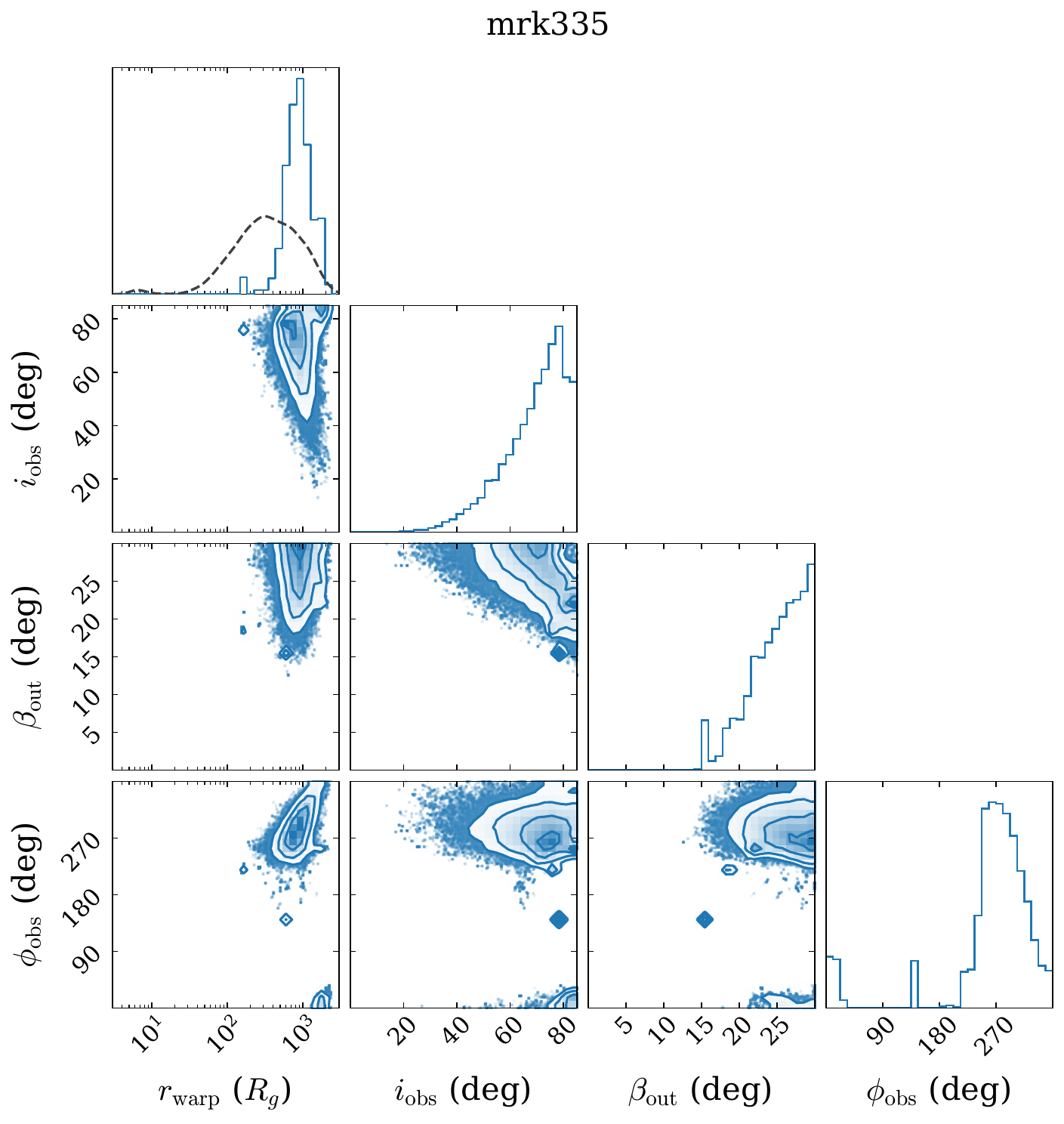}\\[0.35em]
\caption{Same as Figure~\ref{fig:corners}, continued.}
\label{fig:corners_continued}
\end{figure*}

\begin{figure*}[]
\centering
\includegraphics[width=0.45\textwidth]{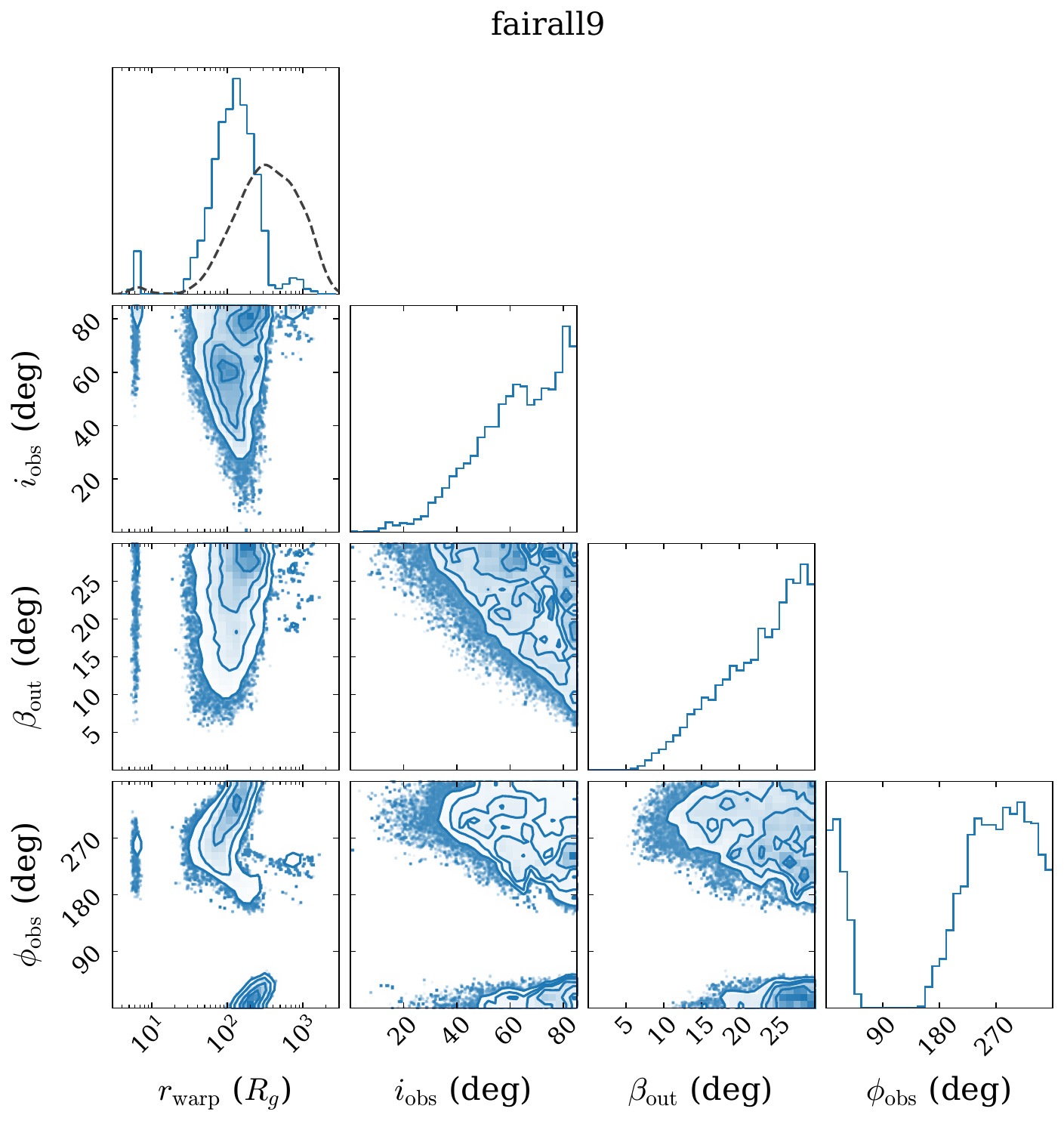}\hfill
\includegraphics[width=0.45\textwidth]{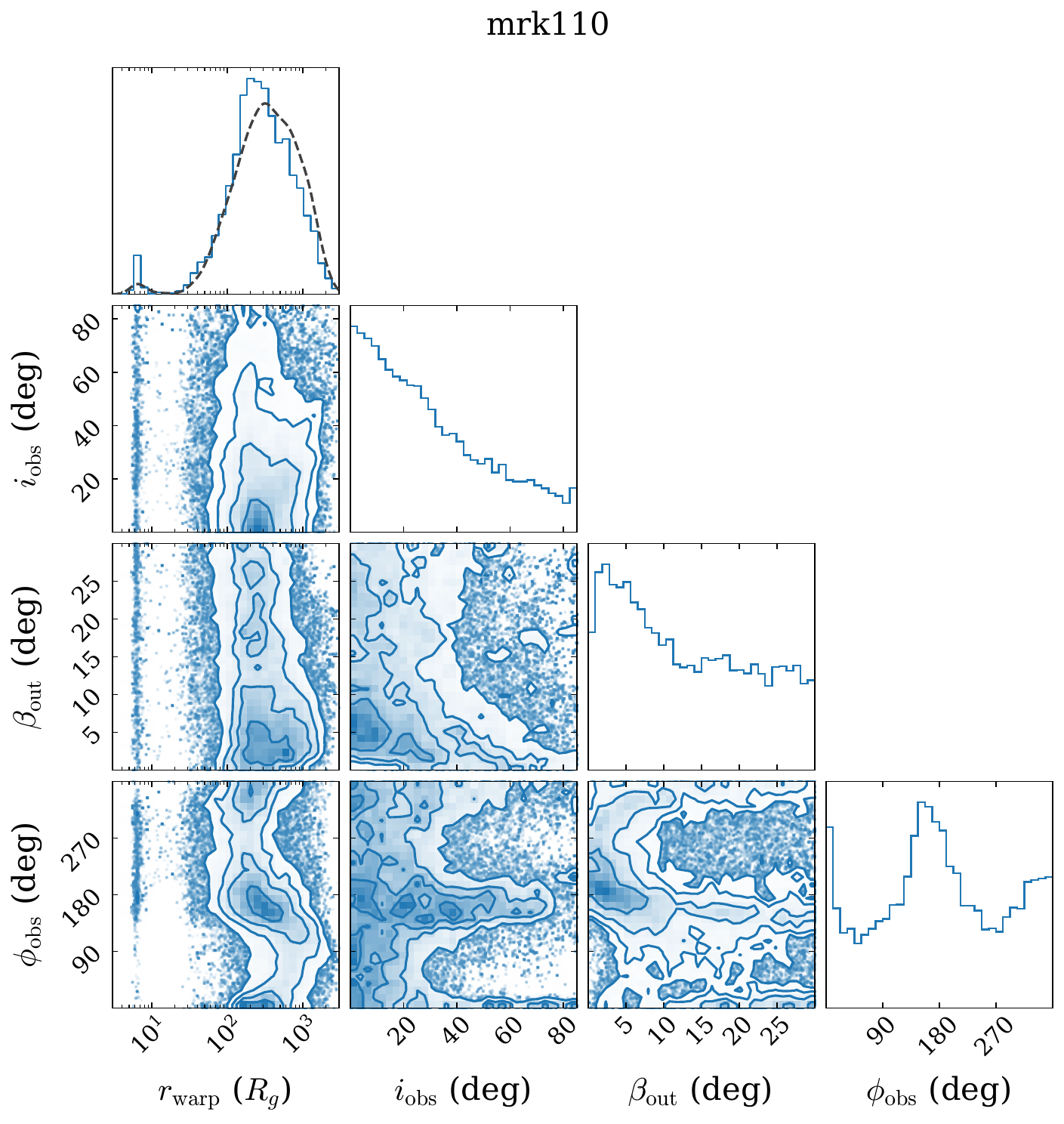}\\[0.35em]
\includegraphics[width=0.45\textwidth]{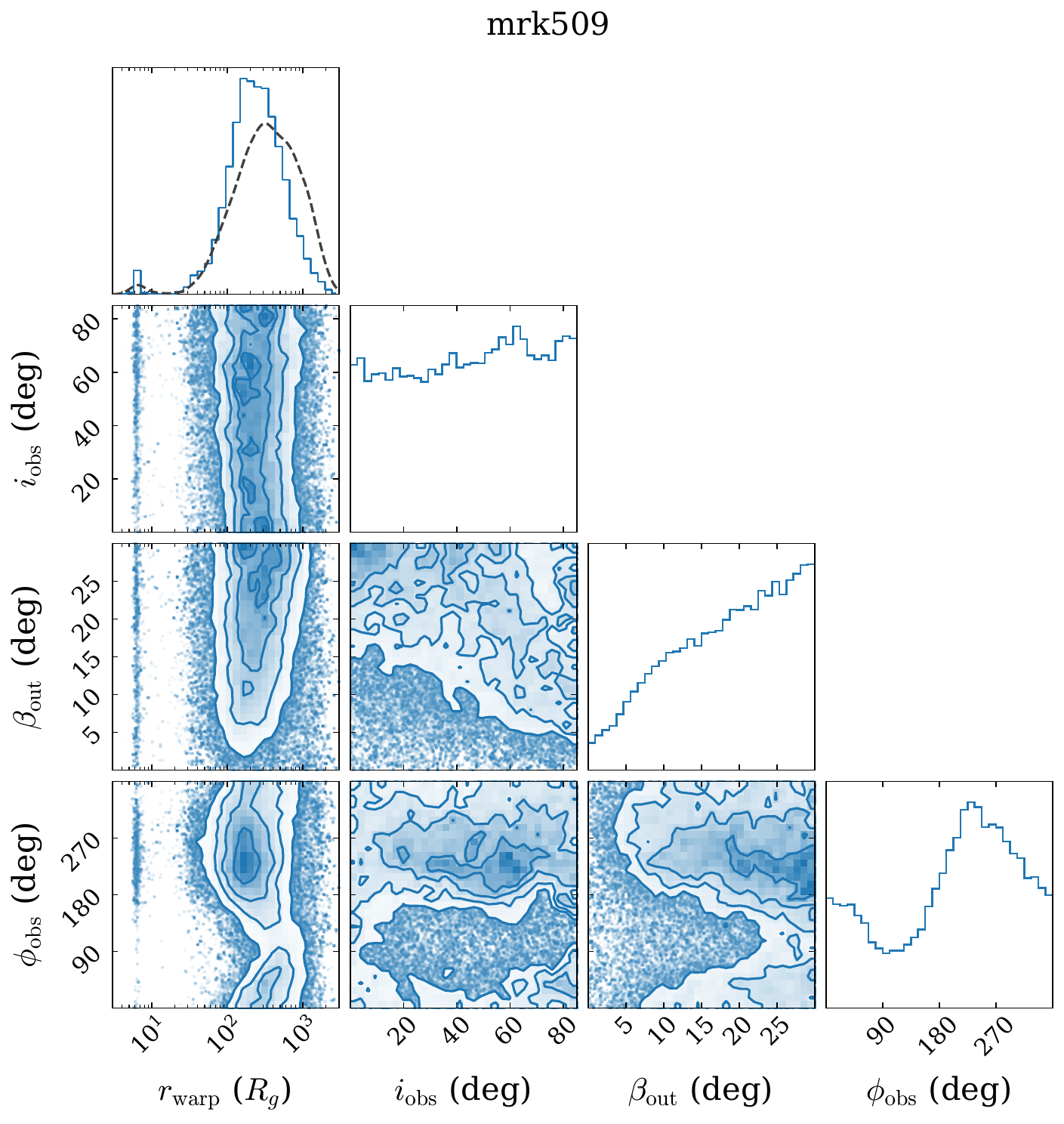}\hfill
\includegraphics[width=0.45\textwidth]{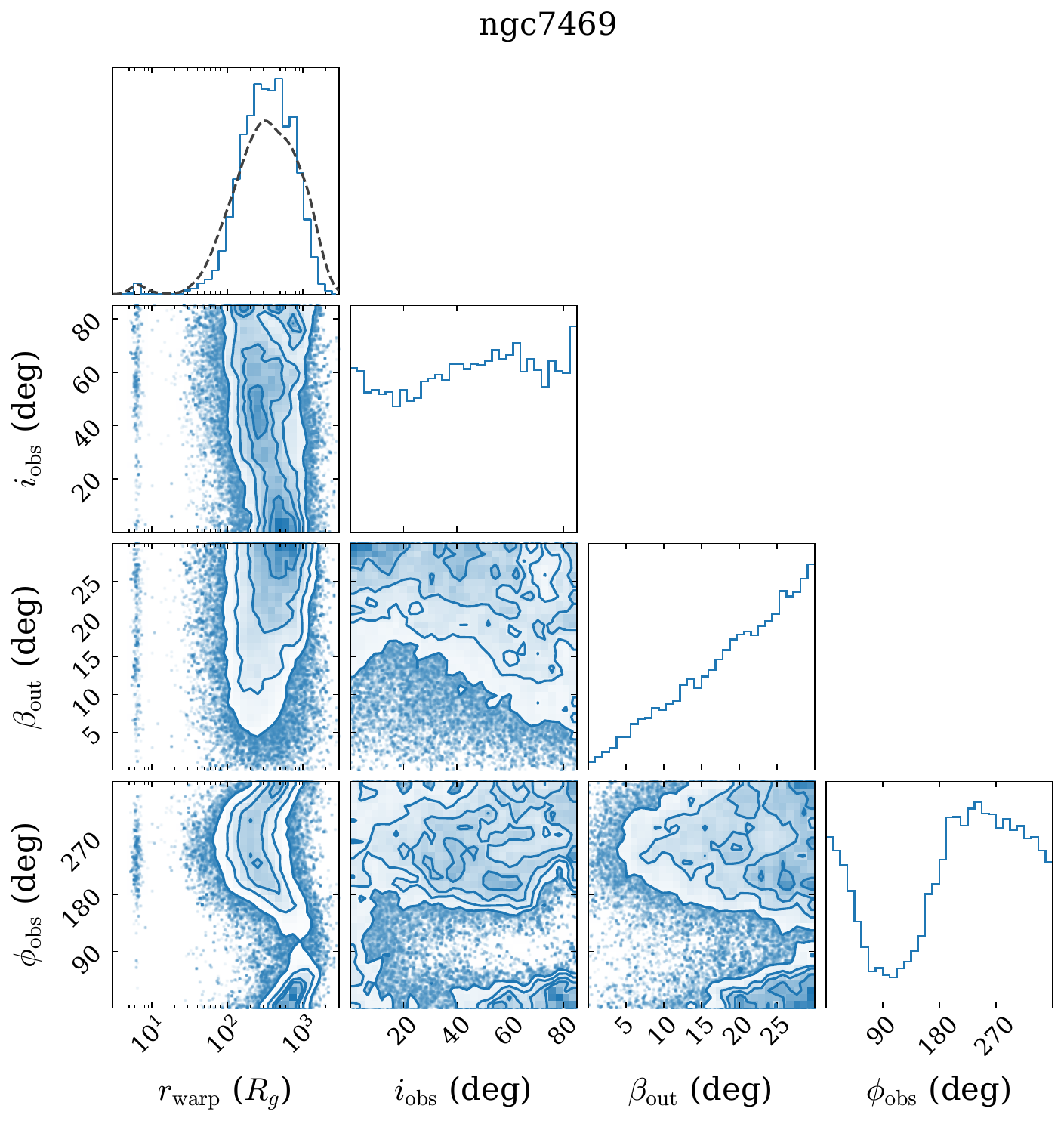}
\caption{Same as Figure~\ref{fig:corners}, continued.}
\label{fig:corners_continued_2}
\end{figure*}

Figure~\ref{fig:5548corners} shows the NGC~5548 posteriors for the ICCF and frequency-resolved fits.
Figures~\ref{fig:corners}--\ref{fig:corners_continued_2} give the corresponding corners for the ten Table~\ref{tab:others} campaigns after NGC~5548.

\clearpage

\bibliographystyle{aasjournalv7}
\bibliography{refs}

@ARTICLE{Cackett2021,
       author = {{Cackett}, Edward M. and {Bentz}, Misty C. and {Kara}, Erin},
        title = "{Reverberation mapping of active galactic nuclei: from X-ray corona to dusty torus}",
      journal = {iScience},
         year = 2021,
        month = jun,
       volume = {24},
       number = {6},
        pages = {102557},
          doi = {10.1016/j.isci.2021.102557},
archivePrefix = {arXiv},
       eprint = {2105.06926},
 primaryClass = {astro-ph.GA},
       adsurl = {https://ui.adsabs.harvard.edu/abs/2021iSci...24j2557C}
}

@ARTICLE{Cackett2022,
       author = {{Cackett}, Edward M. and {Zoghbi}, Abderahmen and {Ulrich}, Otho},
        title = "{Frequency-resolved Lags in UV/Optical Continuum Reverberation Mapping}",
      journal = {\apj},
         year = 2022,
        month = jan,
       volume = {925},
       number = {1},
          eid = {29},
        pages = {29},
          doi = {10.3847/1538-4357/ac3913},
archivePrefix = {arXiv},
       eprint = {2109.02155},
 primaryClass = {astro-ph.GA},
       adsurl = {https://ui.adsabs.harvard.edu/abs/2022ApJ...925...29C}
}

@ARTICLE{Cackett2007,
       author = {{Cackett}, Edward M. and {Horne}, Keith and {Winkler}, Hartmut},
        title = "{Testing thermal reprocessing in active galactic nuclei accretion discs}",
      journal = {\mnras},
         year = 2007,
        month = sep,
       volume = {380},
       number = {2},
        pages = {669-682},
          doi = {10.1111/j.1365-2966.2007.12098.x},
archivePrefix = {arXiv},
       eprint = {0706.1464},
 primaryClass = {astro-ph},
       adsurl = {https://ui.adsabs.harvard.edu/abs/2007MNRAS.380..669C}
}

@ARTICLE{Krolik1991,
  author = {{Krolik}, J.~H. and {Horne}, K. and {Kallman}, T.~R. and {Malkan}, M.~A. and {Edelson}, R.~A. and {Kriss}, G.~A.},
  title = "{Ultraviolet variability of NGC 5548: Dynamics of the continuum production region and geometry of the broad-line region}",
  journal = {\apj},
  year = 1991,
  volume = {371},
  pages = {541},
  doi = {10.1086/169918}
}

@ARTICLE{Collier1999,
  author = {{Collier}, S. and {Horne}, K. and {Wanders}, I. and {Peterson}, B.~M.},
  title = "{A new direct method for measuring the Hubble constant from reverberating accretion discs in active galaxies}",
  journal = {\mnras},
  year = 1999,
  volume = {302},
  pages = {L24},
  doi = {10.1046/j.1365-8711.1999.02250.x}
}

@ARTICLE{Sergeev2005,
  author = {{Sergeev}, S.~G. and {Doroshenko}, V.~T. and {Golubinskiy}, Yu.~V. and {Merkulova}, N.~I. and {Sergeeva}, E.~A.},
  title = "{Lag-Luminosity Relationship for Interband Lags between Variations in B, V, R, and I Bands in Active Galactic Nuclei}",
  journal = {\apj},
  year = 2005,
  volume = {622},
  pages = {129},
  doi = {10.1086/427820}
}

@ARTICLE{Speicher2025,
       author = {{Speicher}, J. and {Blaes}, O.},
        title = "{Thermal Spectra of Warped and Broken Accretion Disks}",
      journal = {\apj},
         year = 2025,
        month = feb,
       volume = {980},
       number = {1},
          eid = {143},
        pages = {143},
          doi = {10.3847/1538-4357/adadf4},
archivePrefix = {arXiv},
       eprint = {2501.14629},
 primaryClass = {astro-ph.HE},
       adsurl = {https://scixplorer.org/abs/2025ApJ...980..143S}
}

@ARTICLE{Peng2025,
       author = {{Peng}, Yue-Chang and {Wang}, Jian-Min and {Du}, Pu and {Zhai}, Shuo and {Li}, Yan-Rong},
        title = "{Warped Accretion Disks and Quasars with Episodic Periodicity of Long-term Variations}",
      journal = {\apj},
         year = 2025,
        month = jan,
       volume = {978},
       number = {1},
          eid = {103},
        pages = {103},
          doi = {10.3847/1538-4357/ad9560},
archivePrefix = {arXiv},
       eprint = {2412.17728},
 primaryClass = {astro-ph.HE},
       adsurl = {https://scixplorer.org/abs/2025ApJ...978..103P}
}

@ARTICLE{Fausnaugh2016,
       author = {{Fausnaugh}, M.~M. and {Denney}, K.~D. and {Barth}, A.~J. and others},
        title = "{Space Telescope and Optical Reverberation Mapping Project. III. Optical Continuum Emission and Broadband Time Delays in NGC 5548}",
      journal = {\apj},
         year = 2016,
        month = apr,
       volume = {821},
       number = {1},
          eid = {56},
        pages = {56},
          doi = {10.3847/0004-637X/821/1/56},
archivePrefix = {arXiv},
       eprint = {1510.05648},
 primaryClass = {astro-ph.GA},
       adsurl = {https://ui.adsabs.harvard.edu/abs/2016ApJ...821...56F}
}

@ARTICLE{Guo2022,
       author = {{Guo}, Wei-Jian and {Li}, Yan-Rong and {Zhang}, Zhi-Xiang and {Ho}, Luis C. and {Wang}, Jian-Min},
        title = "{Accretion Disk Size Measurements of Active Galactic Nuclei Monitored by the Zwicky Transient Facility}",
      journal = {\apj},
         year = 2022,
        month = apr,
       volume = {929},
       number = {1},
          eid = {19},
        pages = {19},
          doi = {10.3847/1538-4357/ac4e84},
archivePrefix = {arXiv},
       eprint = {2201.08533},
 primaryClass = {astro-ph.GA},
       adsurl = {https://ui.adsabs.harvard.edu/abs/2022ApJ...929...19G}
}

@ARTICLE{Fu2026,
       author = {{Fu}, Manqi and {Zhou}, Shuying and {Guo}, Hengxiao and {Zhang}, Zhi-Xiang and {Marculewicz}, Marcin and {Sun}, Mouyuan},
        title = "{Disentangling Disk and Broad-Line Region Continuum Emission in a Sample of Active Galactic Nuclei}",
      journal = {arXiv e-prints},
         year = 2026,
        month = nov,
          eid = {arXiv:2611.27051},
        pages = {arXiv:2611.27051},
          doi = {10.48550/arXiv.2611.27051},
archivePrefix = {arXiv},
       eprint = {2611.27051},
 primaryClass = {astro-ph.HE}
}

@ARTICLE{Edelson2019,
       author = {{Edelson}, R. and {Gelbord}, J. and {Cackett}, E. and {Peterson}, B.~M. and {Horne}, K. and {Barth}, A.~J. and {Starkey}, D.~A. and {Bentz}, M. and {Brandt}, W.~N. and {Goad}, M. and {Joner}, M. and {Korista}, K. and {Netzer}, H. and {Page}, K. and {Uttley}, P. and {Vaughan}, S. and {Breeveld}, A. and {Cenko}, S.~B. and {Done}, C. and {Evans}, P. and {Fausnaugh}, M. and {Ferland}, G. and {Gonzalez-Buitrago}, D. and {Gropp}, J. and {Grupe}, D. and {Kaastra}, J. and {Kennea}, J. and {Kriss}, G. and {Mathur}, S. and {Mehdipour}, M. and {Mudd}, D. and {Nousek}, J. and {Schmidt}, T. and {Vestergaard}, M. and {Villforth}, C.},
        title = "{The First Swift Intensive AGN Accretion Disk Reverberation Mapping Survey}",
      journal = {\apj},
         year = 2019,
        month = jan,
       volume = {870},
       number = {2},
          eid = {123},
        pages = {123},
          doi = {10.3847/1538-4357/aaf3b4},
archivePrefix = {arXiv},
       eprint = {1811.07956},
 primaryClass = {astro-ph.HE},
       adsurl = {https://ui.adsabs.harvard.edu/abs/2019ApJ...870..123E}
}

@ARTICLE{Starkey2017,
       author = {{Starkey}, D. and {Horne}, Keith and {Fausnaugh}, M.~M. and {Peterson}, B.~M. and {Bentz}, M.~C. and {Kochanek}, C.~S. and {Denney}, K.~D. and {Edelson}, R. and {Goad}, M.~R. and {De Rosa}, G. and {Anderson}, M.~D. and {Ar{\'e}valo}, P. and {Barth}, A.~J. and {Bazhaw}, C. and {Borman}, G.~A. and {Boroson}, T.~A. and {Bottorff}, M.~C. and {Brandt}, W.~N. and {Breeveld}, A.~A. and {Cackett}, E.~M. and {Carini}, M.~T. and {Croxall}, K.~V. and {Crenshaw}, D.~M. and {Dalla Bont{\`a}}, E. and {De Lorenzo-C{\'a}ceres}, A. and {Dietrich}, M. and {Efimova}, N.~V. and {Ely}, J. and {Evans}, P.~A. and {Filippenko}, A.~V. and {Flatland}, K. and {Gehrels}, N. and {Geier}, S. and {Gelbord}, J.~M. and {Gonzalez}, L. and {Gorjian}, V. and {Grier}, C.~J. and {Grupe}, D. and {Hall}, P.~B. and {Hicks}, S. and {Horenstein}, D. and {Hutchison}, T. and {Im}, M. and {Jensen}, J.~J. and {Joner}, M.~D. and {Jones}, J. and {Kaastra}, J. and {Kaspi}, S. and {Kelly}, B.~C. and {Kennea}, J.~A. and {Kim}, S.~C. and {Kim}, M. and {Klimanov}, S.~A. and {Korista}, K.~T. and {Kriss}, G.~A. and {Lee}, J.~C. and {Leonard}, D.~C. and {Lira}, P. and {MacInnis}, F. and {Manne-Nicholas}, E.~R. and {Mathur}, S. and {McHardy}, I.~M. and {Montouri}, C. and {Musso}, R. and {Nazarov}, S.~V. and {Norris}, R.~P. and {Nousek}, J.~A. and {Okhmat}, D.~N. and {Pancoast}, A. and {Parks}, J.~R. and {Pei}, L. and {Pogge}, R.~W. and {Pott}, J. -U. and {Rafter}, S.~E. and {Rix}, H. -W. and {Saylor}, D.~A. and {Schimoia}, J.~S. and {Schn{\"u}lle}, K. and {Sergeev}, S.~G. and {Siegel}, M.~H. and {Spencer}, M. and {Sung}, H. -I. and {Teems}, K.~G. and {Turner}, C.~S. and {Uttley}, P. and {Vestergaard}, M. and {Villforth}, C. and {Weiss}, Y. and {Woo}, J. -H. and {Yan}, H. and {Young}, S. and {Zheng}, W. and {Zu}, Y.},
        title = "{Space Telescope and Optical Reverberation Mapping Project.VI. Reverberating Disk Models for NGC 5548}",
      journal = {\apj},
         year = 2017,
        month = jan,
       volume = {835},
       number = {1},
          eid = {65},
        pages = {65},
          doi = {10.3847/1538-4357/835/1/65},
archivePrefix = {arXiv},
       eprint = {1611.06051},
 primaryClass = {astro-ph.GA},
       adsurl = {https://ui.adsabs.harvard.edu/abs/2017ApJ...835...65S}
}

@ARTICLE{Zanazzi2019,
  author = {{Zanazzi}, J.~J. and {Lai}, Dong},
  title = "{Tidal disruption event discs around supermassive black holes: disc warp and inclination evolution}",
  journal = {\mnras},
  year = 2019,
  volume = {487},
  pages = {4965},
  doi = {10.1093/mnras/stz1610}
}

@ARTICLE{Bardeen1975,
  author = {{Bardeen}, James M. and {Petterson}, Jacobus A.},
  title = "{The Lense-Thirring Effect and Accretion Disks around Kerr Black Holes}",
  journal = {\apjl},
  year = 1975,
  volume = 195,
  pages = {L65},
  doi = {10.1086/181711}
}

@ARTICLE{Papaloizou1983,
  author = {{Papaloizou}, J.~C.~B. and {Pringle}, J.~E.},
  title = {The time-dependence of non-planar accretion discs},
  journal = {\mnras},
  year = {1983},
  volume = {202},
  pages = {1181},
  doi = {10.1093/mnras/202.4.1181}
}

@ARTICLE{Pringle1992,
  author = {{Pringle}, J.~E.},
  title = "{A simple model for the viscous evolution of warped accretion discs}",
  journal = {\mnras},
  year = 1992,
  volume = 258,
  pages = 811,
  doi = {10.1093/mnras/258.4.811}
}

@ARTICLE{Ogilvie1999,
  author = {{Ogilvie}, Gordon I.},
  title = "{The non-linear fluid dynamics of a warped accretion disc}",
  journal = {\mnras},
  year = 1999,
  volume = 304,
  pages = 557,
  doi = {10.1046/j.1365-8711.1999.02340.x}
}

@ARTICLE{Shakura1973,
  author = {{Shakura}, N.~I. and {Sunyaev}, R.~A.},
  title = "{Black holes in binary systems. Observational appearance.}",
  journal = {\aap},
  year = 1973,
  volume = 24,
  pages = 337
}

@ARTICLE{Rees1984,
  author = {{Rees}, M.~J.},
  title = "{Black Hole Models for Active Galactic Nuclei}",
  journal = {\araa},
  year = 1984,
  volume = {22},
  pages = {471},
  doi = {10.1146/annurev.aa.22.090184.002351}
}

@ARTICLE{Montano2026,
       author = {{Montano}, John W. and {Barth}, Aaron J. and {Horne}, Keith and {Cackett}, Edward M. and {De Rosa}, Gisella and {Homayouni}, Y. and {Kara}, Erin A. and {Kriss}, Gerard A. and {Landt}, Hermine and {Apolonio}, Gilvan G. and {Arav}, Nahum and {Boizelle}, Benjamin D. and {Dalla Bont{\`a}}, Elena and {Chelouche}, Doron and {Dehghanian}, Maryam and {Edelson}, Rick and {Ferland}, Gary J. and {Fian}, Carina and {Sobrino Figaredo}, Catalina and {Goad}, Michael R. and {Gonzalez-Buitrago}, Diego H. and {Guo}, Wei-Jian and {Hu}, Chen and {Ili{\'c}}, Dragana and {Joner}, Michael D. and {Kaspi}, Shai and {Kochanek}, Christopher S. and {Kova{\v{c}}evi{\'c}}, Andjelka B. and {Lewin}, Collin and {Li}, Sha-Sha and {Li}, Yan-Rong and {Liu}, Jun-Rong and {Miller}, Jake A. and {Neustadt}, Jack M.~M. and {Netzer}, Hagai and {Ochner}, Paolo and {Partington}, Ethan R. and {Pizzella}, Alessandro and {Plesha}, Rachel and {Popovi{\'c}}, Luka {\v{C}}. and {Sanmartim}, David and {Hern{\'a}ndez Santisteban}, Juan V. and {Vestergaard}, Marianne and {Wooley}, Jack H.~F. and {Yang}, Sen and {Yao}, Zhu-Heng and {Zaidouni}, Fatima},
        title = "{AGN STORM 2. XII. Ground-based Optical Photometry and Lag Measurements of Mrk 817}",
      journal = {\apj},
         year = 2026,
        month = jun,
       volume = {1003},
       number = {2},
          eid = {147},
        pages = {147},
          doi = {10.3847/1538-4357/ae6103},
archivePrefix = {arXiv},
       eprint = {2605.02875},
 primaryClass = {astro-ph.GA},
       adsurl = {https://scixplorer.org/abs/2026ApJ..1003..147M}
}

@ARTICLE{Lewin2024,
       author = {{Lewin}, Collin and {Kara}, Erin and {Barth}, Aaron J. and others},
        title = "{AGN STORM 2. VII. A Frequency-resolved Map of the Accretion Disk in Mrk 817: Simultaneous X-Ray Reverberation and UVOIR Disk Reprocessing Time Lags}",
      journal = {\apj},
         year = 2024,
        month = oct,
       volume = {974},
       number = {2},
          eid = {271},
        pages = {271},
          doi = {10.3847/1538-4357/ad6b08},
archivePrefix = {arXiv},
       eprint = {2409.09115},
 primaryClass = {astro-ph.HE},
       adsurl = {https://ui.adsabs.harvard.edu/abs/2024ApJ...974..271L}
}

@ARTICLE{Nixon2012,
  author = {{Nixon}, C. and {King}, A. and {Price}, D. and {Frank}, J.},
  title = "{Tearing up the Disk: How Black Holes Accrete}",
  journal = {\apjl},
  year = 2012,
  volume = {757},
  pages = {L24},
  doi = {10.1088/2041-8205/757/2/L24},
  eprint = {1209.1393},
  archivePrefix = {arXiv},
  primaryClass = {astro-ph.HE}
}

@ARTICLE{Dogan2018,
  author = {{Do{\u{g}}an}, S. and {Nixon}, C.~J. and {King}, A.~R. and {Pringle}, J.~E.},
  title = "{Instability of warped discs}",
  journal = {\mnras},
  year = 2018,
  volume = {476},
  pages = {1519},
  doi = {10.1093/mnras/sty155},
  eprint = {1801.05426},
  archivePrefix = {arXiv},
  primaryClass = {astro-ph.HE}
}

@ARTICLE{Liska2019,
  author = {{Liska}, M. and {Tchekhovskoy}, A. and {Ingram}, A. and {van der Klis}, M.},
  title = "{Bardeen--Petterson alignment, jets and magnetic truncation in GRMHD simulations of tilted thin accretion discs}",
  journal = {\mnras},
  year = 2019,
  volume = {487},
  pages = {550},
  doi = {10.1093/mnras/stz834},
  eprint = {1810.00883},
  archivePrefix = {arXiv},
  primaryClass = {astro-ph.HE}
}

@ARTICLE{Raj2021,
  author = {{Raj}, A. and {Nixon}, C.~J. and {Do{\u{g}}an}, S.},
  title = "{Disk Tearing: Numerical Investigation of Warped Disk Instability}",
  journal = {\apj},
  year = 2021,
  volume = {909},
  pages = {81},
  doi = {10.3847/1538-4357/abdc24},
  eprint = {2101.05822},
  archivePrefix = {arXiv},
  primaryClass = {astro-ph.HE}
}

@ARTICLE{Kaaz2023,
  author = {{Kaaz}, N. and {Liska}, M.~T.~P. and {Jacquemin-Ide}, J. and {Andalman}, Z.~L. and {Musoke}, G. and {Tchekhovskoy}, A. and {Porth}, O.},
  title = "{Nozzle Shocks, Disk Tearing, and Streamers Drive Rapid Accretion in 3D GRMHD Simulations of Warped Thin Disks}",
  journal = {\apj},
  year = 2023,
  volume = {955},
  pages = {72},
  doi = {10.3847/1538-4357/ace051},
  eprint = {2210.10053},
  archivePrefix = {arXiv},
  primaryClass = {astro-ph.HE}
}

@ARTICLE{Kaaz2025,
       author = {{Kaaz}, Nicholas and {Liska}, Matthew and {Ward}, Charlotte and {Davelaar}, Jordy},
        title = "{Changing-look Active Galactic Nuclei Powered by Disk Tearing}",
      journal = {\apj},
         year = 2026,
        month = jun,
       volume = {1003},
       number = {2},
          eid = {161},
        pages = {161},
          doi = {10.3847/1538-4357/ae665a},
archivePrefix = {arXiv},
       eprint = {2511.09626},
 primaryClass = {astro-ph.HE},
       adsurl = {https://scixplorer.org/abs/2026ApJ..1003..161K}
}

@ARTICLE{Chen2026,
  author = {{Chen}, Bo-An and {You}, Bei and {Miniutti}, Giovanni and {Jiang}, Ning and {Pan}, Zhen and {Yang}, Tao and {Fan}, Xi-Long and {Liao}, Kai and {Ding}, Xu-Heng and {Zhu}, Zong-Hong and {Yang}, Shuai-Kang and {Xu}, Sai-En and {He}, Han and {Fan}, Xiao},
  title = "{Quasiperiodic eruptions from warped disk collisions with EMRIs: Brightness recurrence correlation and gravitational-wave follow-up}",
  journal = {\prd},
  year = 2026,
  month = nov,
  volume = {114},
  number = {10},
  eid = {103037},
  pages = {103037},
  doi = {10.1103/c326-h7cs},
  eprint = {2605.24905},
  archivePrefix = {arXiv},
  primaryClass = {astro-ph.HE}
}

@ARTICLE{Cackett2018,
  author = {{Cackett}, E.~M. and {Chiang}, C.-Y. and {McHardy}, I. and {Edelson}, R. and {Goad}, M.~R. and {Horne}, K. and {Korista}, K.~T.},
  title = "{Accretion Disk Reverberation with Hubble Space Telescope Observations of NGC 4593: Evidence for Diffuse Continuum Lags}",
  journal = {\apj},
  year = 2018,
  volume = {857},
  pages = {53},
  doi = {10.3847/1538-4357/aab4f7},
  eprint = {1712.04025},
  archivePrefix = {arXiv},
  primaryClass = {astro-ph.HE}
}

@ARTICLE{Kara2023,
  author = {{Kara}, E. and {Barth}, A.~J. and {Cackett}, E.~M. and others},
  title = "{The Intensive Continuum Reverberation Mapping Campaign of Mrk 335}",
  journal = {\apj},
  year = 2023,
  volume = {947},
  pages = {62},
  doi = {10.3847/1538-4357/acbcd3},
  eprint = {2302.07342},
  archivePrefix = {arXiv},
  primaryClass = {astro-ph.HE}
}

@ARTICLE{Feng2026,
       author = {{Feng}, Hai-Cheng and {Li}, Sha-Sha and {Sun}, Mouyuan and {Pinto}, Ciro and {Zhou}, Shuying and {Xu}, Yerong and {Bai}, J.~M. and {Dalla Bont{\`a}}, Elena and {Dong}, ZhongNan and {Kumari}, Neeraj and {Lin}, Jiaqi and {Liu}, H.~T. and {Lu}, Kai-Xing and {Ma}, Bin and {Mao}, Ji-Rong and {Nardini}, Emanuele and {Piconcelli}, Enrico and {Pintore}, Fabio and {Wang}, Jian-Guo and {Xiong}, Ding-Rong},
        title = "{Discovery of a Luminosity-dependent Continuum Lag in NGC 4151 from Photometric and Spectroscopic Continuum Reverberation Mapping}",
      journal = {\apj},
         year = 2026,
        month = feb,
       volume = {997},
       number = {2},
          eid = {326},
        pages = {326},
          doi = {10.3847/1538-4357/ae30db},
archivePrefix = {arXiv},
       eprint = {2512.18276},
 primaryClass = {astro-ph.GA},
       adsurl = {https://scixplorer.org/abs/2026ApJ...997..326F}
}

@ARTICLE{Kynoch2025,
       author = {{Kynoch}, D. and {McHardy}, I.~M. and {Cackett}, E.~M. and {Gelbord}, J. and {Hern{\'a}ndez Santisteban}, J.~V. and {Horne}, K. and {Miller}, J.~A. and {Netzer}, H. and {Done}, C. and {Edelson}, R. and {Fausnaugh}, M.~M. and {Goad}, M.~R. and {Peterson}, B.~M. and {Vincentelli}, F.~M.},
        title = "{Intensive X-Ray/UVOIR continuum reverberation mapping of the Seyfert AGN MCG +08-11-11}",
      journal = {\mnras},
         year = 2026,
        month = mar,
       volume = {546},
       number = {3},
          eid = {stag025},
        pages = {stag025},
          doi = {10.1093/mnras/stag025},
archivePrefix = {arXiv},
       eprint = {2511.05342},
 primaryClass = {astro-ph.GA},
       adsurl = {https://scixplorer.org/abs/2026MNRAS.546ag025K}
}

@ARTICLE{Korista2001,
  author = {{Korista}, K.~T. and {Goad}, M.~R.},
  title = "{The Variable Diffuse Continuum Emission of Broad-Line Clouds}",
  journal = {\apj},
  year = 2001,
  volume = {553},
  pages = {695},
  doi = {10.1086/320964}
}

@ARTICLE{Scheuer1996,
  author = {{Scheuer}, P.~A.~G. and {Feiler}, R.},
  title = "{The realignment of a black hole misaligned with its accretion disc}",
  journal = {\mnras},
  year = 1996,
  volume = {282},
  pages = {291},
  doi = {10.1093/mnras/282.1.291}
}

@ARTICLE{Li2013,
  author = {{Li}, Yan-Rong and {Wang}, Jian-Min and {Cheng}, Cheng and {Qiu}, Jie},
  title = "{Evolution of Warped Accretion Disks in Active Galactic Nuclei. I. Roles of Feeding at the Outer Boundaries}",
  journal = {\apj},
  year = 2013,
  volume = {764},
  pages = {16},
  doi = {10.1088/0004-637X/764/1/16},
  eprint = {1212.2871},
  archivePrefix = {arXiv},
  primaryClass = {astro-ph.HE}
}

@ARTICLE{Li2015,
  author = {{Li}, Yan-Rong and {Wang}, Jian-Min and {Cheng}, Cheng and {Qiu}, Jie},
  title = "{Alignments of Black Holes with Their Warped Accretion Disks and Episodic Lifetimes of Active Galactic Nuclei}",
  journal = {\apj},
  year = 2015,
  volume = {804},
  pages = {45},
  doi = {10.1088/0004-637X/804/1/45},
  eprint = {1503.00432},
  archivePrefix = {arXiv},
  primaryClass = {astro-ph.GA}
}

@ARTICLE{Fausnaugh2018,
  author = {{Fausnaugh}, M.~M. and {Starkey}, D.~A. and {Horne}, K. and others},
  title = "{Continuum Reverberation Mapping of the Seyfert 1 Galaxies NGC~2617 and MCG~$+$08$-$11$-$011}",
  journal = {\apj},
  year = 2018,
  volume = {854},
  pages = {107},
  doi = {10.3847/1538-4357/aaaa2b},
  eprint = {1801.09692},
  archivePrefix = {arXiv},
  primaryClass = {astro-ph.GA}
}

@ARTICLE{HernandezSantisteban2020,
  author = {{Hern{\'a}ndez Santisteban}, J.~V. and {Edelson}, R. and {Horne}, K. and others},
  title = "{Intensive disc-reverberation mapping of Fairall 9: first year of Swift and LCO monitoring}",
  journal = {\mnras},
  year = 2020,
  volume = {498},
  pages = {5399},
  doi = {10.1093/mnras/staa2365},
  eprint = {2008.02134},
  archivePrefix = {arXiv},
  primaryClass = {astro-ph.HE}
}

@ARTICLE{Lobban2020,
  author = {{Lobban}, A.~P. and {Zola}, S. and {Pajdosz-{\'S}mierciak}, U. and others},
  title = "{X-ray, UV and optical time delays in the bright Seyfert galaxy Ark 120 with co-ordinated Swift and ground-based observations}",
  journal = {\mnras},
  year = 2020,
  volume = {494},
  pages = {1165},
  doi = {10.1093/mnras/staa630},
  eprint = {2002.12348},
  archivePrefix = {arXiv},
  primaryClass = {astro-ph.HE}
}

@ARTICLE{Vincentelli2021,
  author = {{Vincentelli}, F.~M. and {McHardy}, I. and {Cackett}, E.~M. and others},
  title = "{The short and long timescale continuum reverberation lags of Mrk~110}",
  journal = {\mnras},
  year = 2021,
  volume = {504},
  pages = {4337},
  doi = {10.1093/mnras/stab1033},
  eprint = {2104.04530},
  archivePrefix = {arXiv},
  primaryClass = {astro-ph.HE}
}

@ARTICLE{Pahari2020,
  author = {{Pahari}, M. and {McHardy}, I.~M. and {Vincentelli}, F. and others},
  title = "{Evidence for variability timescale dependent UV/X-ray delay in Seyfert 1 AGN NGC 7469}",
  journal = {\mnras},
  year = 2020,
  volume = {494},
  pages = {4057},
  doi = {10.1093/mnras/staa1055},
  eprint = {2004.07901},
  archivePrefix = {arXiv},
  primaryClass = {astro-ph.HE}
}

@ARTICLE{Mummery2026,
       author = {{Mummery}, Andrew and {Quataert}, Eliot},
        title = "{Observational signatures of warped accretion flows in tidal disruption events}",
      journal = {arXiv e-prints},
         year = 2026,
        month = sep,
          eid = {arXiv:2609.29787},
        pages = {arXiv:2609.29787},
          doi = {10.48550/arXiv.2609.29787},
archivePrefix = {arXiv},
       eprint = {2609.29787},
 primaryClass = {astro-ph.HE},
       adsurl = {https://scixplorer.org/abs/2026arXiv260929787M}
}

@ARTICLE{Edelson2015,
  author = {{Edelson}, R. and {Gelbord}, J.~M. and {Horne}, K. and {McHardy}, I.~M. and others},
  title = "{Space Telescope and Optical Reverberation Mapping Project. II. Swift and HST Reverberation Mapping of the Accretion Disk of NGC 5548}",
  journal = {\apj},
  year = 2015,
  volume = {806},
  pages = {129},
  doi = {10.1088/0004-637X/806/1/129},
  eprint = {1501.05951},
  archivePrefix = {arXiv},
  primaryClass = {astro-ph.HE}
}

@ARTICLE{Shappee2014,
  author = {{Shappee}, B.~J. and {Prieto}, J.~L. and {Grupe}, D. and {Kochanek}, C.~S. and others},
  title = "{The Man behind the Curtain: X-Rays Drive the UV through NIR Variability in the 2013 Active Galactic Nucleus Outburst in NGC 2617}",
  journal = {\apj},
  year = 2014,
  volume = {788},
  pages = {48},
  doi = {10.1088/0004-637X/788/1/48},
  eprint = {1310.2241},
  archivePrefix = {arXiv},
  primaryClass = {astro-ph.HE}
}

@ARTICLE{Lawther2018,
  author = {{Lawther}, D. and {Goad}, M.~R. and {Korista}, K.~T. and {Ulrich}, O. and {Vestergaard}, M.},
  title = "{Quantifying the diffuse continuum contribution of BLR clouds to AGN continuum lags}",
  journal = {\mnras},
  year = 2018,
  volume = {481},
  pages = {533},
  doi = {10.1093/mnras/sty2242},
  eprint = {1808.04798},
  archivePrefix = {arXiv},
  primaryClass = {astro-ph.GA}
}

@ARTICLE{KoristaGoad2019,
  author = {{Korista}, Kirk T. and {Goad}, Michael R.},
  title = "{The diffuse continuum contribution of BLR clouds to AGN continuum lags and the ``accretion disk size problem''}",
  journal = {\mnras},
  year = 2019,
  volume = {489},
  pages = {5284},
  doi = {10.1093/mnras/stz2330},
  eprint = {1908.07757},
  archivePrefix = {arXiv},
  primaryClass = {astro-ph.GA}
}

@ARTICLE{Netzer2022,
  author = {{Netzer}, Hagai},
  title = "{Testing broad-line region models with reverberation mapping continuum lags}",
  journal = {\mnras},
  year = 2022,
  volume = {509},
  pages = {2637},
  doi = {10.1093/mnras/stab3133},
  eprint = {2110.05512},
  archivePrefix = {arXiv},
  primaryClass = {astro-ph.GA}
}

@ARTICLE{Netzer2025,
       author = {{Netzer}, Hagai and {Goad}, Michael R. and {Barth}, Aaron J. and {Cackett}, Edward M. and {Horne}, Keith and {Hu}, Chen and {Kara}, Erin and {Korista}, Kirk T. and {Kriss}, Gerard A. and {Lewin}, Collin and {Montano}, John and {Arav}, Nahum and {Behar}, Ehud and {Brotherton}, Michael S. and {Chelouche}, Doron and {De Rosa}, Gisella and {Dalla Bont{\`a}}, Elena and {Dehghanian}, Maryam and {Ferland}, Gary J. and {Fian}, Carina and {Homayouni}, Yasaman and {Ili{\'c}}, Dragana and {Kaspi}, Shai and {Kova{\v{c}}evi{\'c}}, Andjelka B. and {Landt}, Hermine and {{\v{C}}. Popovi{\'c}}, Luka and {Storchi-Bergmann}, Thaisa and {Wang}, Jian-Min and {Zaidouni}, Fatima},
        title = "{AGN STORM 2. X. The Origin of the Interband Continuum Delays in Mrk 817}",
      journal = {\apj},
         year = 2024,
        month = nov,
       volume = {976},
       number = {1},
          eid = {59},
        pages = {59},
          doi = {10.3847/1538-4357/ad8160},
archivePrefix = {arXiv},
       eprint = {2410.02652},
 primaryClass = {astro-ph.GA},
       adsurl = {https://scixplorer.org/abs/2024ApJ...976...59N}
}

@ARTICLE{Chelouche2019,
  author = {{Chelouche}, Doron and {Pozo Nu{\~n}ez}, Francisco and {Kaspi}, Shai},
  title = "{Direct evidence of non-disk optical continuum emission around an active black hole}",
  journal = {Nature Astronomy},
  year = 2019,
  volume = {3},
  pages = {251},
  doi = {10.1038/s41550-018-0659-x}
}

@ARTICLE{Hall2018,
  author = {{Hall}, Patrick B. and {Sarrouh}, Ghassan T. and {Horne}, Keith},
  title = "{Non-Blackbody Disks Can Help Explain Inferred AGN Accretion Disk Sizes}",
  journal = {\apj},
  year = 2018,
  volume = {854},
  pages = {93},
  doi = {10.3847/1538-4357/aaa768},
  eprint = {1801.04891},
  archivePrefix = {arXiv},
  primaryClass = {astro-ph.GA}
}

@ARTICLE{Gardner2017,
  author = {{Gardner}, Emma and {Done}, Chris},
  title = "{The origin of the UV/optical lags in NGC~5548}",
  journal = {\mnras},
  year = 2017,
  volume = {470},
  pages = {3591},
  doi = {10.1093/mnras/stx946},
  eprint = {1603.09564},
  archivePrefix = {arXiv},
  primaryClass = {astro-ph.HE}
}

@ARTICLE{Sun2019,
  author = {{Sun}, Mouyuan and {Xue}, Yongquan and {Trump}, Jonathan R. and {Gu}, Wei-Min},
  title = "{Winds can ``blow up'' AGN accretion disc sizes}",
  journal = {\mnras},
  year = 2019,
  volume = {482},
  pages = {2788},
  doi = {10.1093/mnras/sty2885},
  eprint = {1806.08575},
  archivePrefix = {arXiv},
  primaryClass = {astro-ph.GA}
}

@ARTICLE{Sun2020CHAR,
  author = {{Sun}, Mouyuan and {Xue}, Yongquan and {Brandt}, W.~N. and {Gu}, Wei-Min and {Trump}, Jonathan R. and {Cai}, Zhenyi and {He}, Zhicheng and {Lin}, Da-bin and {Liu}, Tong and {Wang}, Junxian},
  title = "{Corona-heated Accretion-disk Reprocessing: A Physical Model to Decipher the Melody of AGN UV/Optical Twinkling}",
  journal = {\apj},
  year = 2020,
  month = mar,
  volume = {891},
  number = {2},
  eid = {178},
  pages = {178},
  doi = {10.3847/1538-4357/ab789e},
  eprint = {2002.08564},
  archivePrefix = {arXiv},
  primaryClass = {astro-ph.HE}
}

@ARTICLE{Chen2024CHAR,
  author = {{Chen}, Jie and {Sun}, Mouyuan and {Zhang}, Zhi-Xiang},
  title = "{Corona-heated Accretion-disk Reprocessing: Frequency-resolved Lag Predictions for UV/Optical Reverberation Mapping of Active Galactic Nuclei}",
  journal = {\apj},
  year = 2024,
  volume = {962},
  pages = {134},
  doi = {10.3847/1538-4357/ad16ea},
  eprint = {2312.09590},
  archivePrefix = {arXiv},
  primaryClass = {astro-ph.HE}
}

@ARTICLE{Chen2024RNAAS,
       author = {{Chen}, Jie and {Sun}, Mouyuan and {Zhou}, Shuying},
        title = "{Frequency-resolved Lag Predictions of the Corona-heated Accretion-disk Reprocessing Model Agree Well with the UV/Optical Reverberation Mapping of Mrk~817}",
      journal = {RNAAS},
         year = 2024,
        month = oct,
       volume = {8},
       number = {10},
        pages = {253},
          doi = {10.3847/2515-5172/ad83d1}
}

@ARTICLE{Chan2025,
  author = {{Chan}, James Hung-Hsu and {Fagin}, Joshua and {Best}, Henry and {O'Dowd}, Matthew J.},
  title = "{Reverberation Mapping of Lamppost and Wind Structures in Accretion Thin Disks}",
  journal = {\apj},
  year = 2025,
  volume = {978},
  pages = {54},
  doi = {10.3847/1538-4357/ad93af},
  eprint = {2410.18181},
  archivePrefix = {arXiv},
  primaryClass = {astro-ph.GA}
}

@ARTICLE{Wang2025,
       author = {{Wang}, Yi-Lin and {Liu}, Jun-Rong and {Wang}, Jian-Min},
        title = "{Continuum reverberation mapping of accretion disks depending on the vertical structures in active galactic nuclei}",
      journal = {\aap},
         year = 2025,
        month = mar,
       volume = {695},
          eid = {A143},
        pages = {A143},
          doi = {10.1051/0004-6361/202452114},
       adsurl = {https://scixplorer.org/abs/2025A&A...695A.143W}
}

@ARTICLE{Starkey2023,
  author = {{Starkey}, D.~A. and {Huang}, Jiamu and {Horne}, Keith and {Lin}, Douglas N.~C.},
  title = "{Rimmed and rippled accretion disc models to explain AGN continuum lags}",
  journal = {\mnras},
  year = 2023,
  volume = {519},
  number = {2},
  pages = {2754--2768},
  doi = {10.1093/mnras/stac3579},
  eprint = {2212.01379},
  archivePrefix = {arXiv},
}

@ARTICLE{Secunda2026,
       author = {{Secunda}, Amy and {Jiang}, Yan-Fei and {Greene}, Jenny E.},
        title = "{Disk Structure May Determine AGN Variability and Explain the Accretion Disk Size Problem: No Broad Line Region Required}",
      journal = {arXiv e-prints},
         year = 2026,
        month = oct,
          eid = {arXiv:2610.12462},
        pages = {arXiv:2610.12462},
          doi = {10.48550/arXiv.2610.12462},
archivePrefix = {arXiv},
       eprint = {2610.12462},
 primaryClass = {astro-ph.HE},
       adsurl = {https://scixplorer.org/abs/2026arXiv261012462S}
}

@ARTICLE{Bachev1999,
  author = {{Bachev}, R.},
  title = "{Emission lines from illuminated warped accretion disks in AGN}",
  journal = {\aap},
  year = 1999,
  volume = {348},
  pages = {71},
  eprint = {astro-ph/9905310},
  archivePrefix = {arXiv},
  primaryClass = {astro-ph}
}

@ARTICLE{Wu2010,
  author = {{Wu}, Sheng-Miao and {Chen}, Lei and {Yuan}, Feng},
  title = "{Reprocessed emission from warped accretion discs induced by the Bardeen--Petterson effect}",
  journal = {\mnras},
  year = 2010,
  volume = {402},
  pages = {537},
  doi = {10.1111/j.1365-2966.2009.15908.x},
  eprint = {0910.4108},
  archivePrefix = {arXiv},
  primaryClass = {astro-ph.HE}
}

@ARTICLE{Zhang2019,
  author = {{Zhang}, Wenda and {Yu}, Wenfei and {Karas}, Vladim{\'\i}r and {Dov{\v{c}}iak}, Michal},
  title = "{Probing the Bardeen--Petterson Effect in Tidal Disruption Events with Spectral Line Reverberation Mapping}",
  journal = {\apj},
  year = 2019,
  volume = {884},
  pages = {72},
  doi = {10.3847/1538-4357/ab3e3e},
  eprint = {1908.09093},
  archivePrefix = {arXiv},
  primaryClass = {astro-ph.HE}
}

@ARTICLE{Brandt2018,
       author = {{Brandt}, W.~N. and {Ni}, Q. and {Yang}, G. and {Anderson}, S.~F. and {Assef}, R.~J. and {Barth}, A.~J. and {Bauer}, F.~E. and {Bongiorno}, A. and {Chen}, C.-T. and {De Cicco}, D. and {Gezari}, S. and {Grier}, C.~J. and {Hall}, P.~B. and {Hoenig}, S.~F. and {Lacy}, M. and {Li}, J. and {Luo}, B. and {Paolillo}, M. and {Peterson}, B.~M. and {Popovi{\'c}}, L.~C. and {Richards}, G.~T. and {Shemmer}, O. and {Shen}, Y. and {Sun}, M. and {Timlin}, J.~D. and {Trump}, J.~R. and {Vito}, F. and {Yu}, Z.},
        title = "{Active Galaxy Science in the LSST Deep-Drilling Fields: Footprints, Cadence Requirements, and Total-Depth Requirements}",
      journal = {arXiv e-prints},
         year = 2018,
        month = nov,
          eid = {arXiv:1811.06542},
        pages = {arXiv:1811.06542},
          doi = {10.48550/arXiv.1811.06542},
archivePrefix = {arXiv},
       eprint = {1811.06542},
 primaryClass = {astro-ph.IM},
       adsurl = {https://scixplorer.org/abs/2018arXiv181106542B}
}

@ARTICLE{Yu2020,
  author = {{Kova{\v{c}}evi{\'c}}, Andjelka B. and {Radovi{\'c}}, Viktor and {Ili{\'c}}, Dragana and {Popovi{\'c}}, Luka {\v{C}}. and others},
  title = "{Quasar Accretion Disk Sizes from Continuum Reverberation Mapping in the DES Standard-star Fields}",
  journal = {\apjs},
  year = 2020,
  volume = {246},
  pages = {16},
  doi = {10.3847/1538-4365/ab5e7a},
  eprint = {1811.03638},
  archivePrefix = {arXiv},
  primaryClass = {astro-ph.GA}
}

@ARTICLE{Kovacevic2022,
  author = {{Kova{\v{c}}evi{\'c}}, Andjelka B. and {{\v{C}}aki}, Dragana Ili{\'c} and {Popovi{\'c}}, Luka {\v{C}}. and others},
  title = "{The LSST Era of Supermassive Black Hole Accretion-disk Reverberation Mapping}",
  journal = {\apjs},
  year = 2022,
  volume = {262},
  pages = {49},
  doi = {10.3847/1538-4365/ac88ce},
  eprint = {2208.06203},
  archivePrefix = {arXiv},
  primaryClass = {astro-ph.GA}
}

@ARTICLE{PozoNunez2023,
  author = {{Pozo Nu{\~n}ez}, F. and {Bruckmann}, C. and {Desamutara}, S. and {Czerny}, B. and {Panda}, S. and {Lobban}, A.~P.},
  title = "{Modelling photometric reverberation mapping data for the next generation of big data surveys. Quasar accretion discs sizes with the LSST}",
  journal = {\mnras},
  year = 2023,
  volume = {522},
  pages = {2002},
  doi = {10.1093/mnras/stad286},
  eprint = {2212.09161},
  archivePrefix = {arXiv},
  primaryClass = {astro-ph.GA}
}

@ARTICLE{Jung2026,
       author = {{Jung}, Sungho and {Woo}, Jong-Hak},
        title = "{Unveiling Accretion-disk Reverberation beneath Broad-line Region Contamination with TILDE}",
      journal = {\apj},
         year = 2026,
        month = nov,
       volume = {1011},
       number = {1},
          eid = {94},
        pages = {94},
          doi = {10.3847/1538-4357/aeac1f},
archivePrefix = {arXiv},
       eprint = {2610.29173},
 primaryClass = {astro-ph.GA},
       adsurl = {https://scixplorer.org/abs/2026ApJ..1011...94J}
}

@ARTICLE{Lewin2023,
  author = {{Lewin}, Collin and {Kara}, Erin and {Cackett}, Edward M. and others},
  title = "{X-Ray/UVOIR Frequency-resolved Time Lag Analysis of Mrk 335 Reveals Accretion Disk Reprocessing}",
  journal = {\apj},
  year = 2023,
  volume = {954},
  pages = {33},
  doi = {10.3847/1538-4357/ace77b},
  eprint = {2307.11145},
  archivePrefix = {arXiv},
  primaryClass = {astro-ph.HE}
}

@ARTICLE{Natarajan1998,
  author = {{Natarajan}, Priyamvada and {Pringle}, J.~E.},
  title = "{The Alignment of Disk and Black Hole Spins in Active Galactic Nuclei}",
  journal = {\apjl},
  year = 1998,
  volume = {506},
  pages = {L97},
  doi = {10.1086/311658},
  eprint = {astro-ph/9808187},
  archivePrefix = {arXiv},
  primaryClass = {astro-ph}
}

@ARTICLE{King2006,
  author = {{King}, A.~R. and {Pringle}, J.~E.},
  title = "{Growing supermassive black holes by chaotic accretion}",
  journal = {\mnras},
  year = 2006,
  volume = {373},
  pages = {L90},
  doi = {10.1111/j.1745-3933.2006.00249.x},
  eprint = {astro-ph/0609598},
  archivePrefix = {arXiv},
  primaryClass = {astro-ph}
}

@ARTICLE{King2005,
  author = {{King}, A.~R. and {Lubow}, S.~H. and {Ogilvie}, G.~I. and {Pringle}, J.~E.},
  title = "{Aligning spinning black holes and accretion discs}",
  journal = {\mnras},
  year = 2005,
  volume = {363},
  pages = {49},
  doi = {10.1111/j.1365-2966.2005.09378.x},
  eprint = {astro-ph/0507098},
  archivePrefix = {arXiv},
  primaryClass = {astro-ph}
}

@ARTICLE{Lodato2006,
  author = {{Lodato}, G. and {Pringle}, J.~E.},
  title = "{The evolution of misaligned accretion discs and spinning black holes}",
  journal = {\mnras},
  year = 2006,
  volume = {368},
  pages = {1196},
  doi = {10.1111/j.1365-2966.2006.10194.x},
  eprint = {astro-ph/0602306},
  archivePrefix = {arXiv},
  primaryClass = {astro-ph}
}

@ARTICLE{Lewin2025,
       author = {{Lewin}, Collin and {Kara}, Erin and {Panagiotou}, Christos and {Cackett}, Edward M. and {Gelbord}, Jonathan and {Hern{\'a}ndez Santisteban}, Juan V. and {Horne}, Keith and {Kriss}, Gerard A.},
        title = "{The Accretion Disk Size Problem in AGN Disk Reverberation Mapping Is an Obscuration Effect: A Uniform AGN Sample Study with Swift}",
      journal = {\apj},
         year = 2025,
        month = nov,
       volume = {993},
       number = {2},
          eid = {245},
        pages = {245},
          doi = {10.3847/1538-4357/ae0b6c},
archivePrefix = {arXiv},
       eprint = {2509.25315},
 primaryClass = {astro-ph.HE},
       adsurl = {https://scixplorer.org/abs/2025ApJ...993..245L}
}

@ARTICLE{Marculewicz2023,
       author = {{Marculewicz}, Marcin and {Sun}, Mouyuan and {Wu}, Jianfeng and {Zhang}, Zhixiang},
        title = "{The Disk Reverberation Mapping of X-Ray Weak Quasars: A Case Study of SDSS J153913.47+395423.4}",
      journal = {\apj},
         year = 2023,
        month = oct,
       volume = {956},
       number = {2},
        pages = {126},
          doi = {10.3847/1538-4357/acf312},
archivePrefix = {arXiv},
       eprint = {2308.11310},
 primaryClass = {astro-ph.HE}
}

@ARTICLE{Marculewicz2026,
       author = {{Marculewicz}, Marcin and {Cackett}, Edward M. and {Carroll}, Russell W.},
        title = {Testing X-ray reprocessing through optical continuum reverberation mapping of the X-ray weak AGN Mrk~304},
      journal = {\apj},
         year = 2026,
        note = {accepted},
      eprint = {2611.35199},
archivePrefix = {arXiv},
 primaryClass = {astro-ph.HE}
}

@ARTICLE{McHardy2018,
  author = {{McHardy}, I.~M. and {Connolly}, S.~D. and {Horne}, Keith and {Cackett}, E.~M. and others},
  title = "{X-ray/UV/optical variability of NGC 4593 with Swift: reprocessing of X-rays by an extended reprocessor}",
  journal = {\mnras},
  year = 2018,
  volume = {480},
  pages = {2881},
  doi = {10.1093/mnras/sty1983},
  eprint = {1712.07833},
  archivePrefix = {arXiv},
  primaryClass = {astro-ph.HE}
}

@ARTICLE{Guo2022b,
  author = {{Guo}, Hengxiao and {Barth}, Aaron J. and {Wang}, Shu},
  title = "{Active Galactic Nuclei Continuum Reverberation Mapping Based on Zwicky Transient Facility Light Curves}",
  journal = {\apj},
  year = 2022,
  volume = {940},
  pages = {20},
  doi = {10.3847/1538-4357/ac96ec},
  eprint = {2207.06432},
  archivePrefix = {arXiv},
  primaryClass = {astro-ph.GA}
}

@ARTICLE{Edelson2017,
  author = {{Edelson}, R. and {Gelbord}, J. and {Cackett}, E. and {Connolly}, S. and others},
  title = "{Swift Monitoring of NGC 4151: Evidence for a Second X-Ray/UV Reprocessing}",
  journal = {\apj},
  year = 2017,
  volume = {840},
  pages = {41},
  doi = {10.3847/1538-4357/aa6890},
  eprint = {1703.06901},
  archivePrefix = {arXiv},
  primaryClass = {astro-ph.HE}
}

@ARTICLE{Zhou2025,
       author = {{Zhou}, Shuying and {Sun}, Mouyuan and {Feng}, Hai-Cheng and {Li}, Sha-Sha and {Xue}, Yongquan and {Wang}, Jun-Xian and {Cai}, Zhen-Yi and {Bai}, Jin-Ming and {Li}, Danyang and {Guo}, Hengxiao and {Liu}, H.~T. and {Lu}, Kai-Xing and {Mao}, Jirong and {Marculewicz}, Marcin and {Wang}, Jian-Guo},
        title = "{Unprecedented Continuum Time Delay Variation Phenomenon in an Active Supermassive Black Hole}",
      journal = {\apj},
         year = 2025,
        month = jun,
       volume = {986},
       number = {2},
          eid = {137},
        pages = {137},
          doi = {10.3847/1538-4357/add468},
archivePrefix = {arXiv},
       eprint = {2408.11292},
 primaryClass = {astro-ph.HE},
       adsurl = {https://scixplorer.org/abs/2025ApJ...986..137Z}
}

@ARTICLE{Kammoun2019,
  author = {{Kammoun}, E.~S. and {Papadakis}, I.~E. and {Dov{\v{c}}iak}, M.},
  title = "{A Hard Look at Thermal Reverberation and Optical/Ultraviolet Lags in NGC 5548}",
  journal = {\apjl},
  year = 2019,
  volume = {879},
  pages = {L24},
  doi = {10.3847/2041-8213/ab2a72},
  eprint = {1906.02593},
  archivePrefix = {arXiv},
  primaryClass = {astro-ph.HE}
}

@ARTICLE{Kammoun2021,
  author = {{Kammoun}, E.~S. and {Papadakis}, I.~E. and {Dov{\v{c}}iak}, M.},
  title = "{Modelling the UV/optical continuum time-lags in AGN}",
  journal = {\mnras},
  year = 2021,
  volume = {503},
  pages = {4163},
  doi = {10.1093/mnras/stab725},
  eprint = {2103.04892},
  archivePrefix = {arXiv},
  primaryClass = {astro-ph.HE}
}

@ARTICLE{Kammoun2023,
  author = {{Kammoun}, E.~S. and {Robin}, L. and {Papadakis}, I.~E. and {Dov{\v{c}}iak}, M. and {Panagiotou}, C.},
  title = "{Revisiting UV/optical continuum time lags in AGN}",
  journal = {\mnras},
  year = 2023,
  volume = {526},
  pages = {138},
  doi = {10.1093/mnras/stad2701},
  eprint = {2309.05392},
  archivePrefix = {arXiv},
  primaryClass = {astro-ph.HE}
}

@ARTICLE{Salvesen2022,
  author = {{Salvesen}, G.},
  title = "{An Electron-scattering Time Delay in Black Hole Accretion Disks}",
  journal = {\apjl},
  year = 2022,
  volume = {940},
  pages = {L22},
  doi = {10.3847/2041-8213/ac9cdd},
  eprint = {2209.14304},
  archivePrefix = {arXiv},
  primaryClass = {astro-ph.HE}
}

@ARTICLE{ForemanMackey2013,
  author = {{Foreman-Mackey}, D. and {Hogg}, D.~W. and {Lang}, D. and {Goodman}, J.},
  title = "{emcee: The MCMC Hammer}",
  journal = {\pasp},
  year = 2013,
  volume = {125},
  pages = {306},
  doi = {10.1086/670067},
  eprint = {1202.3665},
  archivePrefix = {arXiv},
  primaryClass = {astro-ph.IM}
}

@ARTICLE{Xiang-Gruess2016,
  author = {{Xiang-Gruess}, M. and {Ivanov}, P.~B. and {Papaloizou}, J.~C.~B.},
  title = "{On the formation of a quasi-stationary twisted disc after a tidal disruption event}",
  journal = {\mnras},
  year = 2016,
  volume = {463},
  pages = {2242},
  doi = {10.1093/mnras/stw2130},
  eprint = {1608.05979},
  archivePrefix = {arXiv},
  primaryClass = {astro-ph.HE}
}

@ARTICLE{Ivanov2018,
  author = {{Ivanov}, P.~B. and {Zhuravlev}, V.~V. and {Papaloizou}, J.~C.~B.},
  title = "{The dynamics of a twisted disc formed after the tidal disruption of a star by a rotating black hole}",
  journal = {\mnras},
  year = 2018,
  volume = {481},
  pages = {3470},
  doi = {10.1093/mnras/sty2493},
  eprint = {1809.02585},
  archivePrefix = {arXiv},
  primaryClass = {astro-ph.HE}
}

@ARTICLE{Chakraborty2026,
  author = {{Chakraborty}, Joheen and {Mummery}, Andrew and {Quataert}, Eliot and {Arcodia}, Riccardo and {Linial}, Itai and {Kara}, Erin},
  title = "{Quasi-periodic eruption spectral-timing: EMRIs crossing warped accretion disks}",
  journal = {arXiv e-prints},
  year = 2026,
  month = oct,
  eid = {arXiv:2610.10110},
  pages = {arXiv:2610.10110},
  doi = {10.48550/arXiv.2610.10110},
  archivePrefix = {arXiv},
  eprint = {2610.10110},
  primaryClass = {astro-ph.HE}
}

@ARTICLE{Mummery2026b,
  author = {{Mummery}, Andrew and {Quataert}, Eliot},
  title = "{The chirping of Lense-Thirring precession in tidal disruption event accretion flows}",
  journal = {arXiv e-prints},
  year = 2026,
  month = sep,
  eid = {arXiv:2609.22559},
  pages = {arXiv:2609.22559},
  doi = {10.48550/arXiv.2609.22559},
  archivePrefix = {arXiv},
  eprint = {2609.22559},
  primaryClass = {astro-ph.HE}
}

@ARTICLE{Papoutsis2026,
  author = {{Papoutsis}, M. and {Papadakis}, I.~E. and {Ezhikode}, S.~H. and {Kammoun}, E. and {Panagiotou}, C. and {Dov{\v{c}}iak}, M.},
  title = {{X-ray disc reverberation modelling of the timing and spectral properties of NGC 4151}},
  journal = {arXiv e-prints},
  year = {2026},
  eprint = {2612.22241},
  archivePrefix = {arXiv}
}

@ARTICLE{Zhan2025,
       author = {{Zhan}, Yejing and {You}, Bei and {Ingram}, Adam and {Jiang}, Wenkang and {Wang}, Fayin},
        title = "{Modeling Fast X-Ray Variability around an Accreting Black Hole}",
      journal = {\apj},
         year = 2025,
        month = may,
       volume = {985},
       number = {2},
          eid = {258},
        pages = {258},
          doi = {10.3847/1538-4357/adcf1d},
archivePrefix = {arXiv},
       eprint = {2502.03995},
 primaryClass = {astro-ph.HE}
}

@ARTICLE{You2026,
       author = {{You}, Bei and {Yu}, Wei and {Ingram}, Adam and {De Marco}, Barbara and {Qu}, Jin-Lu and {Zhu}, Zong-Hong and {Santangelo}, Andrea and {Xu}, Sai-En},
        title = "{Reverberation lags viewed in hard X-rays from an accreting stellar-mass black hole}",
      journal = {Nature Communications},
         year = 2026,
        month = feb,
       volume = {17},
       number = {1},
        pages = {2860},
          doi = {10.1038/s41467-026-69604-9},
archivePrefix = {arXiv},
       eprint = {2509.16608},
 primaryClass = {astro-ph.HE}
}

@ARTICLE{Fragile2001,
       author = {{Fragile}, P. Chris and {Mathews}, Grant J. and {Wilson}, James R.},
        title = "{Bardeen-Petterson Effect and Quasi-periodic Oscillations in X-Ray Binaries}",
      journal = {\apj},
         year = 2001,
        month = jun,
       volume = {553},
       number = {2},
        pages = {955-959},
          doi = {10.1086/320990},
archivePrefix = {arXiv},
       eprint = {astro-ph/0007478},
 primaryClass = {astro-ph},
       adsurl = {https://scixplorer.org/abs/2001ApJ...553..955F}
}

@ARTICLE{Martin2008,
       author = {{Martin}, Rebecca G. and {Tout}, Christopher A. and {Pringle}, J.~E.},
        title = "{Alignment time-scale of the microquasar GRO J1655-40}",
      journal = {\mnras},
         year = 2008,
        month = jun,
       volume = {387},
       number = {1},
        pages = {188-196},
          doi = {10.1111/j.1365-2966.2008.13148.x},
archivePrefix = {arXiv},
       eprint = {0802.3912},
 primaryClass = {astro-ph},
       adsurl = {https://scixplorer.org/abs/2008MNRAS.387..188M}
}

@ARTICLE{Tremaine2014,
       author = {{Tremaine}, Scott and {Davis}, Shane W.},
        title = "{Dynamics of warped accretion discs}",
      journal = {\mnras},
         year = 2014,
        month = jun,
       volume = {441},
       number = {2},
        pages = {1408-1434},
          doi = {10.1093/mnras/stu663},
archivePrefix = {arXiv},
       eprint = {1308.1964},
 primaryClass = {astro-ph.HE},
       adsurl = {https://scixplorer.org/abs/2014MNRAS.441.1408T}
}

\end{document}